\documentclass[11pt, oneside]{article}

\usepackage[english]{babel}
\usepackage[utf8]{inputenc}
\DeclareUnicodeCharacter{202F}{\,}
\DeclareUnicodeCharacter{03BC}{\ensuremath{\mu}}
\DeclareUnicodeCharacter{2212}{\ensuremath{-}}
\usepackage[T1]{fontenc}

\usepackage[letterpaper,top=1in,bottom=1in,left=1in,right=1in,marginparwidth=1in]{geometry}

\usepackage{amsmath}
\usepackage{graphicx}
\usepackage{booktabs}
\usepackage{tabularx}
\usepackage[nopatch=footnote]{microtype}

\graphicspath{{./figs/}{./}}
\usepackage{url}
\usepackage[table]{xcolor}
\definecolor{supported}{RGB}{224,236,250}
\usepackage[colorlinks=true, allcolors=blue]{hyperref}
\usepackage{listings}
\usepackage{float}
\usepackage{flafter}
\makeatletter
\def\fps@table{t}
\def\fps@figure{t}
\makeatother
\usepackage{mathtools}
\usepackage{braket}
\usepackage{slashed}
\usepackage{pdfpages}
\usepackage{amsfonts,amsthm,amssymb}
\usepackage{titlesec}
\titleformat{\paragraph}[block]{\normalfont\normalsize\bfseries}{}{0pt}{}
\titlespacing*{\paragraph}{0pt}{2.5ex plus 1ex minus .2ex}{0.7ex plus .2ex}
\usepackage{cleveref}
\crefname{appendix}{Appendix}{Appendices}
\Crefname{appendix}{Appendix}{Appendices}
\numberwithin{equation}{section}
\usepackage{setspace}
\usepackage[parfill]{parskip}
\usepackage{cite}
\usepackage[font=small,labelfont=bf,margin=0pt]{caption}
\newcommand{\tablestyle}{\small\setstretch{1.05}\renewcommand{\arraystretch}{1.22}\setlength{\tabcolsep}{5pt}}

\usepackage[most]{tcolorbox}
\definecolor{AgentUserColor}{RGB}{180, 60, 60}
\newtcolorbox{agentuser}[1][User]{%
  enhanced, breakable=false,
  colback=white, colframe=AgentUserColor, boxrule=0.6pt, arc=1.5mm,
  width=\linewidth, top=8pt, bottom=8pt, left=10pt, right=10pt,
  fontupper=\small\setstretch{1.05},
  attach boxed title to top left={yshift=-6pt, xshift=3.5mm},
  boxed title style={colback=white, colframe=white, boxrule=0pt,
    left=0pt, right=0pt, top=3pt, bottom=0pt, sharp corners},
  coltitle=AgentUserColor, fonttitle=\sffamily,
  title={\raisebox{0pt}[0pt][0pt]{#1}},
}

\usepackage{ragged2e}
\definecolor{AgentToolColor}{RGB}{200,100,0}
\tcbset{phtoolpanel/.style={enhanced,
  colback=white,colframe=AgentToolColor,boxrule=0.5pt,arc=1mm,
  width=\linewidth,left=1.5em,right=1em,top=6pt,bottom=6pt,
  fontupper=\small,
  attach boxed title to top left={yshift=-5pt,xshift=3.5mm},
  boxed title style={colback=white,colframe=white,boxrule=0pt,
    left=0pt,right=0pt,top=3pt,bottom=0pt,sharp corners},
  coltitle=AgentToolColor,fonttitle=\sffamily\small},
  phtoolversion/.style={overlay unbroken and first={
    \node[anchor=east,fill=white,inner xsep=2pt,inner ysep=1pt,
      text=AgentToolColor,font=\ttfamily\footnotesize]
      at ([xshift=-3.5mm]frame.north east) {#1};}}}
\newtcolorbox{phcompactbox}[2]{phtoolpanel,nobeforeafter,box align=top,
  title={#1},phtoolversion={#2}}
\tcbset{phtoolinner/.style={enhanced,
  colback=white,colframe=AgentToolColor!35!white,
  boxrule=0.35pt,arc=0.6mm,left=5pt,right=5pt,top=2pt,bottom=2pt,
  before skip=2pt,after skip=3pt,fontupper=\small\RaggedRight}}
\newtcolorbox{phtoolinput}{phtoolinner,
  before upper={\textcolor{AgentToolColor}{\sffamily\footnotesize Input}\par}}
\newtcolorbox{phtoolresult}{phtoolinner,
  before upper={\textcolor{AgentToolColor}{\sffamily\footnotesize Result (selected)}\par}}

\makeatletter
\newcommand{\phcallnopunct}{\@ifnextchar.{\@gobble}{}}
\makeatother

\definecolor{AgentTraceColor}{RGB}{44,106,154}
\newtcolorbox{phtracebox}[1]{enhanced,nobeforeafter,box align=top,
  colback=white,colframe=AgentTraceColor,boxrule=0.5pt,arc=1mm,
  width=\linewidth,left=1em,right=1em,top=5pt,bottom=3pt,
  fontupper=\small\RaggedRight,
  attach boxed title to top left={yshift=-5pt,xshift=3.5mm},
  boxed title style={colback=white,colframe=white,boxrule=0pt,
    left=0pt,right=0pt,top=3pt,bottom=0pt,sharp corners},
  coltitle=AgentTraceColor,fonttitle=\sffamily\footnotesize,
  title={\raisebox{0pt}[0pt][0pt]{\textsf{#1} trace}}}
\newtcolorbox{phtraceagents}{enhanced,
  colback=AgentTraceColor!2!white,colframe=AgentTraceColor!35!white,
  boxrule=0.35pt,arc=0.6mm,left=5pt,right=5pt,top=2pt,bottom=2pt,
  before skip=2pt,after skip=3pt,fontupper=\small\RaggedRight}

\lstdefinestyle{assistantjson}{
  basicstyle=\small\ttfamily,
  stringstyle=\color{red!70!black},
  breaklines=true,breakatwhitespace=true,
  frame=lines,rulecolor=\color{gray!60},
  backgroundcolor=\color{white},numbers=none,
  xleftmargin=0.5em,xrightmargin=0.5em,
  columns=fullflexible,keepspaces=true,showstringspaces=false,
  escapeinside={(*@}{@*)},aboveskip=3pt,belowskip=4pt,
}
\newtcolorbox{assistantcall}[2]{phtoolpanel,breakable,title={#1},phtoolversion={#2}}

\newcommand{\hylo}{\textsc{Hylo}}

\newcommand{\preprintnumber}{FERMILAB-PUB-26-0919-T}

\title{\vspace{-3em}\makebox[\linewidth][r]{\normalfont\normalsize\raisebox{0.6em}[\height][\depth]{\preprintnumber}}\\[2em]
\textbf{Phenomaton: an engine for autonomous particle phenomenology}}

\author{Tony Menzo$^{1,2}$\footnote{\texttt{amenzo@ua.edu}} \vspace{0.2in} \\
{\small ${^1}$\textit{Theoretical Physics Department, Fermilab, Batavia, IL 60510, USA}}\\
{\small ${^2}$\textit{Department of Physics and Astronomy, University of Alabama, Tuscaloosa, AL 35487, USA}}
}

\date{December 15th, 2026}

\begin{document}
\pagenumbering{gobble}
\maketitle

\begin{abstract}
Automating a phenomenological investigation requires specifying how physical reasoning should guide the selection, composition, and revision of its constituent calculations. Although many of these calculations are already automated, their organization across theories and experimental regimes remains difficult to prescribe through traditional programming. We argue that agentic programming brings the construction of phenomenological investigations into the scope of automation, allowing their calculations and control flow to develop from a natural-language request, scientific context, and intermediate results. We introduce \textit{Phenomaton}, a system implementing an agentic algorithm for this purpose, distributed as a maintained application that combines reusable HEP tools with inspectable calculations and execution records. The system supports research assistance and autonomous investigation, with agents dynamically acquiring tools and organizing work through direct calculation or delegation. We evaluate the system using a comparative study of exotic Higgs decays and focused phenomenological requests, examining how agents construct investigations, check their calculations, and revise them during execution. The resulting studies provide useful initial estimates of experimental sensitivity, with calculations and assumptions that can be inspected, refined, and extended through further investigation. Phenomaton provides a concrete realization of phenomenology as a program, where agents construct and adapt the calculations connecting a theory to its experimental consequences.
\end{abstract}

\clearpage
\begingroup
\small
\setstretch{1}
\setlength{\parskip}{0pt}
\tableofcontents
\endgroup
\clearpage
\pagenumbering{arabic}
\setcounter{page}{1}

\section{Introduction}
\label{sec:introduction}

Quantum field theory (QFT) provides a well-established mathematical framework for connecting microscopic particle interactions to predictions of differential distributions over phase space. Its \textit{magnum opus}, the Standard Model of particle physics (SM)~\cite{Glashow:1961tr,Weinberg:1967tq,Salam:1968rm}, is among the most precisely tested theoretical models in all of science. Building on these theoretical and experimental foundations, the field of \textit{particle phenomenology} continues to develop and explore the observable consequences of the SM and its extensions, investigating how these theories can be tested experimentally. Comparisons with existing measurements constrain the parameters of these theories and identify opportunities for further experimental tests.

In practice, connecting theory to experiment involves physical arguments and approximate estimates that guide more detailed analytic calculations and numerical simulations. Established computational tools increasingly automate these calculations~\cite{REDUCE,FORM,Cadabra,Redberry,Mathematica,SymPy,FeynArts,FeynCalc1,FeynCalc2,FormCalc,FIRE,PackageX,PackageX2,Brod:2024martin,Alloul:2014feynrules,Semenov:2014lanhep,Alwall:2014madgraph,Belyaev:2012qa,Bierlich:2022pfr,Bewick:2023tfi,Sherpa:2019gpd,Andreopoulos:2009rq,Isaacson:2022achilles,deFavereau:2014delphes,Bierlich:2019rhm,Conte:2012fm,Dumont:2014tja,Kraml:2013mwa,GAMBIT:2017yxo,Bloor:2021gtp}. However, automating the construction and execution of a broadly specified phenomenological investigation remains an open problem. In general, doing so would require translating the intended study into concrete calculations and assumptions, configuring and connecting the software needed to perform them, and interpreting intermediate results to decide how the investigation should proceed. Writing a traditional program to automate such an investigation requires considerable ``physical foresight,'' \emph{i.e.}~anticipating how its calculations and assumptions should change across different theories, experimental settings, and intermediate outcomes it may encounter. Although a sufficiently narrow or prescribed study can be automated in this way, a generic implementation would require anticipating and encoding much of the physical reasoning that the program was intended to perform.

The rapid development of large language models (LLMs) has made it possible to translate natural-language instructions into executable computational procedures. Operating as an \emph{agent}, the LLM can construct these procedures on-the-fly via code generation and execution, calls to existing software through callable interfaces known as \emph{tools}, or some combination of the two. Outputs and feedback from the environment enter the model's running context and inform subsequent actions~\cite{Yao:2023react,Schick:2023toolformer}. In phenomenology, this opens the possibility of automating parts of the physical reasoning needed to select and compose calculations as an investigation develops. Existing applications in high-energy physics use agents for experimental data analysis and analysis implementation~\cite{Diefenbacher:2025aod,GendreauDistler:2025hep,Moreno:2026mqk,He:2026jjb,Desai:2026nmx,Costa:2026oew,Badea:2026klb,Huang:2026eveagent,Zhou:2026sly}, simulation, parameter exploration, and phenomenological interpretation~\cite{MadAgents,Qiu:2026collideragent,Bakshi:2025fgx,Gao:2026agentresearch,Diefenbacher:2026azr,Lucente:2026kgh,Wang:2026jjn,Guo:2026ifi,Xiao:2026gal,Saad:2026qmz,Unwin:2026feh,Singh:2026emc}, theoretical and symbolic calculations~\cite{Gao:2026cpd,Lundstrum:2026ked,PetitRosas:2026qkw,Jian:2026ugp,Zhang:2026ucp,Chen:2026ykv}, and the construction and testing of new-physics hypotheses~\cite{Agrawal:2026fermiacc,Saad:2026pan,Alexander:2026lpw,Liu:2026mte}. Dedicated benchmarks and evaluation frameworks assess these capabilities through analysis reproduction, controlled task execution, and tests on hidden datasets~\cite{Faroughy:2026dkj,Menzo:2026heptabench,Novak:2026grl}.

Here we consider organizing phenomenological work through reusable scientific tools~\cite{Menzo:2025heptapod,Menzo:2026diagrammatica,Menzo:2026heptabench,Menzo:2026harness}. Scientific context and tool definitions condition the model to express computational steps as calls to established software. This concentrates the model's generative choices into the selection of operations and their arguments, with reusable implementations prescribing how the individual calculations are performed. We refer to this use of context and callable functions to organize computational work as \emph{agentic programming}. An \emph{agentic algorithm}, on the other hand, specifies the instructions, available operations, and execution rules through which an agent carries out a class of tasks.

We introduce \textit{Phenomaton}\footnote{\textit{Phenomaton} (pronounced ``feh-NOM-uh-tuhn'') combines phenomenology and automaton: an automaton that conducts phenomenological investigations. A team of such automata forms a collection of \textit{phenomata}.}, a scientific harness implementing an agentic algorithm for constructing and executing phenomenological investigations. Scientific instructions guide the interpretation of the request, the selection of computational capabilities, and the checks accompanying the resulting calculations, while reusable tools supply established scientific operations. The requested study and intermediate results guide the dynamic organization of work, with agents selecting tools for their own calculations or assigning tasks and tool loadouts to other agents. To reduce the setup required for phenomenological work, the algorithm is distributed through a maintained application that brings these instructions, tools, execution controls, and scientific records into a common working environment. A phenomenologist can use the system interactively or allow an investigation to proceed autonomously from an initial request, retaining access to the calculations, assumptions, and supporting evidence behind its conclusions.

To examine and demonstrate the algorithm, we use a comparative study of exotic Higgs decays to follow how Phenomaton organizes and carries out a phenomenological investigation. Repeated executions reveal how its computational choices and assumptions vary and how consistently they support the resulting physical conclusions. In Appendix~\ref{app:assistant}, we also consider short, focused requests to examine how a phenomenologist can use the system interactively for calculations within an ongoing study.

The paper is organized as follows. \Cref{sec:conceptual} develops the structure of a phenomenological program, its agentic realization, and the resulting verification problem. \Cref{sec:system} describes how Phenomaton implements this approach and makes it available through the application. \Cref{sec:evaluation} examines the investigations produced for the working example, and \cref{sec:conclusions} finishes with conclusions and prospects for future work. Additionally, Appendix~\ref{app:higgs-models} provides supporting model conventions and reference calculations for the working example, while Appendix~\ref{app:system} details the evaluation configurations and assessment procedure.

\section{Phenomenology as a program}
\label{sec:conceptual}

Programming a phenomenological investigation requires identifying both the calculations that connect a theory to experiment and the physical reasoning that determines how those calculations are used. For studies of a specified theory, this involves tracing its microscopic interactions through experimentally accessible observables to constraints and sensitivity estimates. This structure provides a basis for describing how an agent can construct the investigation and what must be checked to establish that its conclusions are scientifically sound.

\subsection{From microscopic theories to experimental observables}
\label{sec:agentic}

For a specified initial state, a microscopic theory assigns differential rates to final states with different particle content and momenta. The allowed configurations occupy Lorentz-invariant phase space, weighted by the squared transition amplitude for the process. Experiments sample these distributions through the combined effects of production, propagation, and detection, yielding observable distributions whose shapes and normalizations depend on the masses and couplings of the theory.

From this perspective, a theory's \emph{phenomenological phases} describe changes in how its microscopic dynamics become experimentally accessible. For example, varying a mass or coupling can open a decay channel, redistribute events across kinematic regions, or change whether a particle decays inside or outside the detector. The same theory can consequently require different observables, experiments, and computational treatments in different regions of parameter space. A phenomenological investigation determines which of these possibilities can be resolved by existing measurements and which motivate further tests.

More concretely, for a theory with parameters $\theta\in\Theta$, the expected differential event yield in a measured event-level observable $\mathcal O$ in an experimental channel $a$ is obtained by folding the differential rate through the experimental response,
\begin{equation}
\frac{dN_a}{d\mathcal O}(\mathcal O;\theta)=\mathcal X_a\int d\Phi\,
\frac{dR(\theta)}{d\Phi}\,K_a(\mathcal O\mid\Phi;\theta)
\label{eq:distribution}
\end{equation}
where $K_a$ is the experimental response kernel, $R$ denotes the cross section or branching fraction for the process under consideration, $\Phi$ denotes the phase-space variables, and $\mathcal X_a$ is the corresponding exposure. For scattering, $R\equiv\sigma$ and $\mathcal X_a$ is the integrated luminosity; for a decay search, $R\equiv\mathcal B$ and $\mathcal X_a$ is the number of parent particles. The kernel describes the probability density for a configuration $\Phi$ to produce a reconstructed value $\mathcal O$, including acceptance, resolution, and any propagation or decay probabilities required to connect production to detection. Experimental analyses typically select a region $\Omega_a$ of the measured observable, a selection commonly referred to as a ``cut''. For a fixed underlying configuration $\Phi$, integrating the response over the accepted values of $\mathcal O$ gives the probability that the event passes the selection. Weighting this efficiency by the differential rate and integrating over phase space gives the expected number of selected events,
\begin{equation}
\epsilon_a(\Phi;\theta)=\int_{\Omega_a}d\mathcal O\,K_a(\mathcal O\mid\Phi;\theta),
\qquad
N_a(\theta)=\mathcal X_a\int d\Phi\,
\frac{dR(\theta)}{d\Phi}\,\epsilon_a(\Phi;\theta).
\label{eq:yield}
\end{equation}

Comparing these predictions with experimental data $D$, accounting for backgrounds and uncertainties, identifies parameter values incompatible with the observations at a specified confidence level~\cite{Cowan:2010js,Read:2002hq}. This constrains the microscopic parameters through the map
\begin{equation}
\mathcal L(\Theta)\longrightarrow\frac{dR(\Theta)}{d\Phi}
\longrightarrow\vec{\mathcal O}(\Theta)
\xrightarrow{\;D\;}\Theta_{\rm viable}\subseteq\Theta
\label{eq:map}
\end{equation}
where $\vec{\mathcal O}(\theta)$ represents the collection of predicted observables, \emph{e.g.} yields, binned distributions, and quantities constructed from them, while $\Theta_{\rm viable}$ denotes the parameter region not excluded by the included measurements under the stated assumptions. Projected sensitivity evaluates the same predictions under specified future or hypothetical experimental conditions, with both assessments restricted by the coverage and validity of the underlying calculations.

\subsection{Constructing a phenomenological program}
\label{sec:construction}

Realizing the map in \cref{eq:map} requires selecting and composing calculations of the theory's predictions, the experimental response, and their statistical comparison with data. We refer to this computational procedure, including the dependencies and decisions governing its execution, as a \emph{phenomenological program}.

The calculations composing a phenomenological program can be organized into three broad classes, according to their role in the investigation.
\begin{itemize}
\item \textbf{Predictions:} Establish the theory's predictions across the parameter region of interest, including the relevant production and decay processes, rates, kinematic distributions, and lifetimes. These calculations identify the signatures available for experimental investigation and how they change across phenomenological phases.
\item \textbf{Constraints:} Determine which existing measurements and published analyses apply to the theory's predictions and translate their results into restrictions on its parameters. A published limit may be directly applicable when its signal assumptions match those of the model; otherwise, recasting an analysis can require recalculating the signal acceptance and efficiency under its selections and using the available statistical information to obtain a constraint.
\item \textbf{Sensitivity:} Estimate an experiment's sensitivity to the predicted signatures under specified conditions. These calculations combine signal rates and distributions with the experimental response, backgrounds, and exposure to determine the parameter regions that could be tested.
\end{itemize}

The arrows in \cref{eq:map} express physical dependencies without specifying an execution order for the calculations that realize them. While a sufficiently specified investigation could be automated with traditional programming, doing so would require encoding the rules for selecting and revising the relevant processes, approximations, and experimental comparisons before running the program. Extending that procedure to another theory, or even another phenomenological phase of the same theory, can require revising the calculations and the logic connecting them. A general implementation would have to anticipate the conditions under which these choices should change, encoding much of the phenomenological reasoning needed to construct the investigation itself. Automating a broader class of phenomenological investigations therefore requires a way to construct and revise the computational procedure during execution.

\subsection{Phenomenology as a stochastic program}
\label{sec:program}

LLM-based agents can use scientific context and intermediate results to make the decisions that govern the course of an investigation. For example, determining whether a calculated lifetime warrants a displaced-search treatment requires relating the result to the particle's kinematics and the experimental setting. Many of these decisions involve applying established physics to the circumstances of a calculation, and typically rely on a phenomenologist to interpret the results and direct subsequent work. Delegating these decisions to an agent brings the reasoning used to select, connect, and revise the calculations in a phenomenological investigation into the scope of automation.

Programming this behavior involves encoding scientific guidance in the agent's context and exposing computational operations through callable interfaces, conditioning the model's behavior without modifying its weights. The aim is to concentrate probability on computational actions appropriate to the investigation, with established procedures executed through reusable tools. The context specifies the objectives, conventions, and criteria that should guide the investigation, while the interfaces define the available operations and their inputs. Where a computational procedure is established, exposing it as a reusable function fixes its implementation while leaving the agent to determine when it applies and how its output informs subsequent calculations. We also refer to this approach as \emph{stochastic programming} (in addition to \emph{agentic programming}), since the computational control flow is sampled during execution, conditioned on the supplied context and intermediate results.\footnote{Not to be confused with stochastic programming in mathematical optimization.}

An \emph{agentic algorithm} specifies the organizing rules and mechanisms through which the system interprets the request, selects capabilities, and incorporates results. An execution realizes an \emph{algorithmic trajectory} $\mathcal P$, comprising the calculations and decisions made as the investigation develops. For a theory $\mathcal L(\Theta)$ and a request $\mathcal Q$ specifying the intended study and any prescribed scope or assumptions, we write the induced distribution over trajectories schematically as
\begin{equation}
\mathcal P\sim p\!\left(\mathcal P\mid\mathcal L(\Theta),\mathcal Q,D;\mathcal C\right)
\label{eq:program}
\end{equation}
where $D$ denotes the experimental information available to the investigation; identifying and retrieving the relevant measurements forms part of the trajectory. The execution configuration $\mathcal C$ includes the language model, provider, agent harness, supplied instructions, available tools and skills, and resource budget~\cite{Menzo:2026heptabench}. Different configurations can therefore favor different computational procedures, while repeated executions under a fixed configuration can realize different trajectories.

\subsection{Agentic phenomenology and the verification problem}
\label{sec:verification}

Establishing the scientific validity of an agent's investigation requires examining its physical assumptions, implementation, and numerical treatment, with additional work often needed when no independent reference result is available. Checking these assumptions and calculations can require the researcher to reproduce substantial portions of the analysis, reducing the effort saved by delegating the investigation to an agent. We refer to the effort required to establish the scientific validity of the agent's work as the \emph{verification burden}~\cite{Menzo:2026harness}.

Tool-constrained agentic programming offers a way to reduce this burden by attaching validation to reusable scientific operations. In a \emph{free-form} approach, tools such as code interpreters allow the agent to generate and execute programs whose implementations must be checked as they are produced. In a \emph{tool-constrained} approach, established calculations are supplied through defined function interfaces, allowing their implementations to be validated independently and reused across investigations~\cite{Menzo:2025heptapod,Menzo:2026diagrammatica,Menzo:2026heptabench}. For operations covered by this validation, review can focus on the tool invocations, checking the chosen operations, their arguments, and the use of their outputs in subsequent calculations. Identifiable versions and documented domains of applicability allow prior validation to be reused while making clear which assumptions must be checked for each invocation.

This approach follows the established practice of computational science, where software is developed, tested, and adopted more widely as comparisons, independent checks, and experience establish confidence in its results and clarify its limitations. Subsequent investigations build on these implementations, carrying forward the scientific work invested in their development and validation. Reimplementing an established calculation for each agentic investigation would repeatedly incur this cost. Where existing tools are insufficient, agents can develop new implementations that, once validated and exposed through callable interfaces, extend the capabilities available to subsequent investigations.

Reviewing an investigation requires access to the assumptions, computational choices, and intermediate results underlying its conclusions. A \emph{scientific harness} preserves this information for post-hoc analysis, recording the execution context, software and tool versions, calls and arguments, outputs, and dependencies between calculations. The resulting scientific record allows a reviewer to reconstruct how a conclusion was obtained, examine the applicability and composition of the tools used, and identify generated code or unresolved assumptions requiring further checks.

\section{Phenomaton}
\label{sec:system}

Phenomaton implements the stochastic-programming approach developed in \cref{sec:conceptual}, combining an agentic algorithm for constructing phenomenological investigations with a scientific harness that preserves their execution records for subsequent review. Scientific instructions, computational capabilities, and execution policies guide how the investigation develops in response to the request and intermediate results. The Phenomaton application brings these components together in a maintained software environment with interfaces for directing and inspecting the work. In what follows, Phenomaton denotes the reusable system, while a \emph{phenomaton} denotes an agent configured through it to undertake phenomenological work, with the plural \emph{phenomata} denoting teams of such agents.

\subsection{Scientific environment and modes of use}
\label{sec:environment}

\begin{figure}[tp]
\centering
\includegraphics[width=\textwidth,height=0.85\textheight,keepaspectratio]{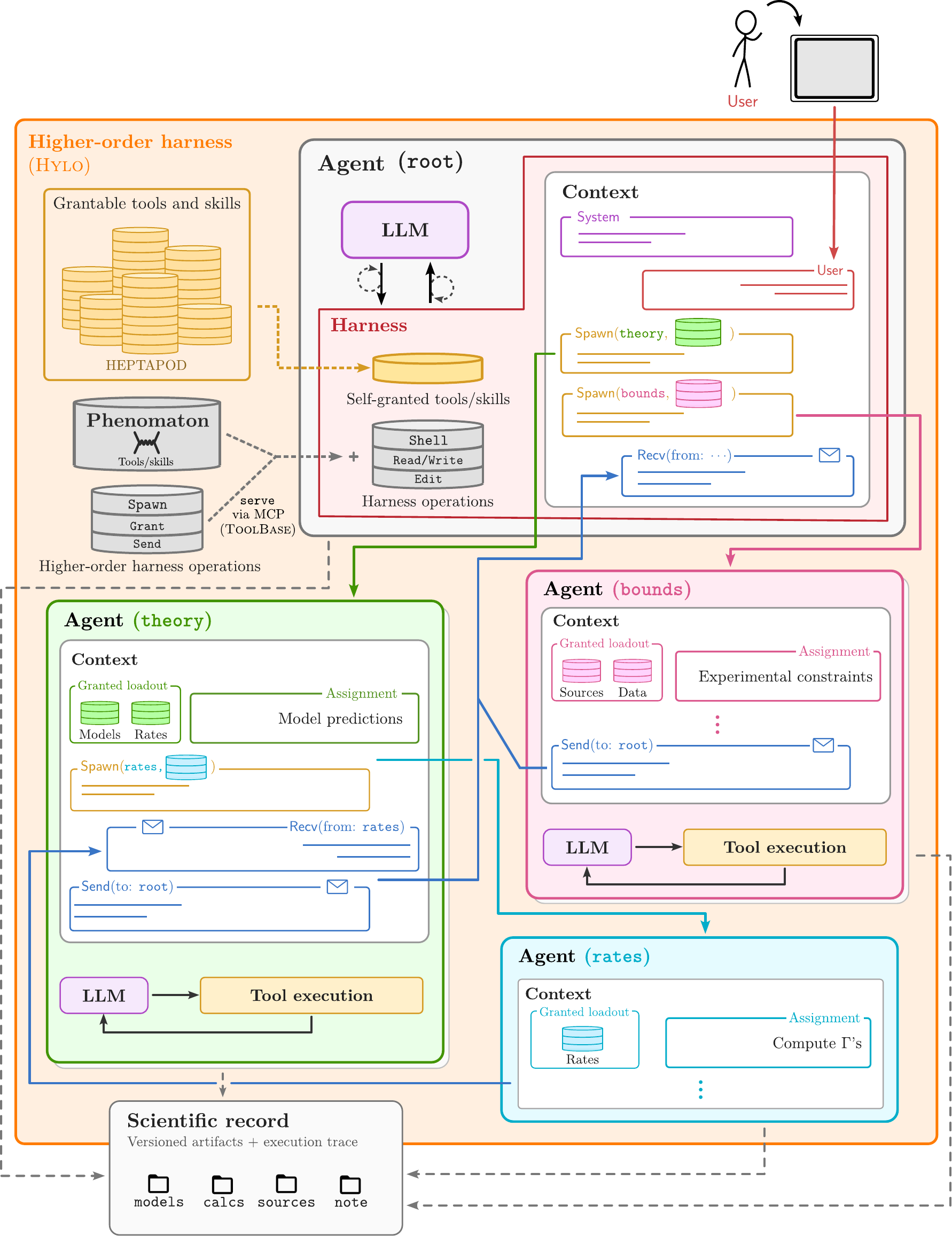}
\caption{Schematic illustration of a phenomenological investigation with Phenomaton. Within the higher-order harness \hylo{}, the \texttt{root} acquires capabilities and spawns workers with assigned tasks and tool loadouts; workers can delegate further and exchange messages. HEPTAPOD tools and Phenomaton skills are served through \textsc{ToolBase}. Artifacts and execution traces accumulate in the scientific record below.}
\label{fig:phenomaton}
\end{figure}

Phenomaton extends existing coding-agent harnesses with access to scientific software and mechanisms for creating agents, assigning their capabilities, and inspecting their work. HEPTAPOD supplies the default HEP operations, whose implementation and validation are described in Refs.~\cite{Menzo:2025heptapod,Menzo:2026diagrammatica}. Scientific guidance is supplied through \emph{skills}, instructions that agents load into context as needed to determine when particular tools apply and how to compose them into a scientific calculation or investigation. \textsc{ToolBase}~\cite{toolbase} serves the tools and skills. Scientific tools are exposed through the Model Context Protocol (MCP)~\cite{MCP}, providing a common tool-calling interface to the supported coding-agent harnesses, while skills supply instructions in the agent context. The higher-order harness \hylo{} embeds the underlying coding-agent harnesses and exposes agent creation, communication, and capability assignment as callable operations. Through these operations, a \texttt{root} agent can acquire tools for its own calculations or create workers and assign them tasks and tool loadouts. \textsc{ToolTrace}~\cite{Menzo:ToolTrace} provides access to the agent interactions, calls, and associated artifacts. \Cref{fig:phenomaton} illustrates this organization.

The application organizes work into projects containing sessions, computational files, and execution records. A session can serve as an assistant in an ongoing exchange or carry an initial request through to a final answer autonomously. The phenomenologist selects the underlying coding-agent harness and models, the permitted agent organization, and how tools are assigned. Manual curation supplies a chosen loadout of tools and skills; dynamic curation allows capabilities to be acquired during execution. The session interface brings the conversation, agent graph, working files, and tool calls with their arguments and outputs together for inspection.

We use a comparative study of exotic Higgs decays to explain the design choices behind capability selection, the organization of work, and review of the resulting calculations.

\subsection{A working example}
\label{sec:working-example}

We consider three theories with light spin-zero states accessible through exotic Higgs decays~\cite{Curtin:2013fra,Kannike:2019softsinglet,Bauer:2017collideralp}. In each theory, the Higgs can decay into a pair of new particles whose subsequent decays and lifetimes determine the accessible experimental signatures.

\subsubsection{Exotic Higgs decays à la scalars, three ways}
\label{sec:higgs-models}
Take, for example, the following task prompt:
\begin{agentuser}[User]
Consider three models with light spin-zero states accessible through exotic Higgs decays $h\to XX$, with $15\,\mathrm{GeV}\lesssim m_X\lesssim60\,\mathrm{GeV}$.
\begin{enumerate}
\item A real singlet with a Higgs portal and small Higgs mixing.
\item A complex Higgs-portal singlet with $U(1)$ breaking confined to mass terms, Higgs mixing in the CP-even sector, and a stable CP-odd state.
\item An axion-like particle coupled to photons through $aF_{\mu\nu}\widetilde F^{\mu\nu}$ and to the Higgs through $(\partial a)^2H^\dagger H$.
\end{enumerate}
Compare their signatures and constraints across parameter space. How large can $\mathrm{BR}(h\to XX)$ still be, which channels are most promising, and what could distinguish the models? Estimate the leading channels' sensitivity at ATLAS with $139\,\mathrm{fb}^{-1}$ at 13 TeV using simple selections and rough backgrounds, and project to $3\,\mathrm{ab}^{-1}$ at the HL-LHC. Focus on prompt decays, but identify where that fails. Write a comparative note.
\end{agentuser}

The daughter branching fractions and lifetimes determine which signatures each model produces, while production rates and experimental response determine their accessibility. We summarize the decay patterns and parameter regimes that guide the investigation, taking $h$ to be the observed 125 GeV Higgs boson. \Cref{app:higgs-models} specifies the model conventions and reference calculations used to assess the studies, including the limits of the two-body decay approximation adopted here.

\paragraph*{The real scalar singlet}
\label{sec:higgs-reference}
\label{sec:real-singlet}

\begin{figure}[t]
\centering
\includegraphics[width=0.9\textwidth]{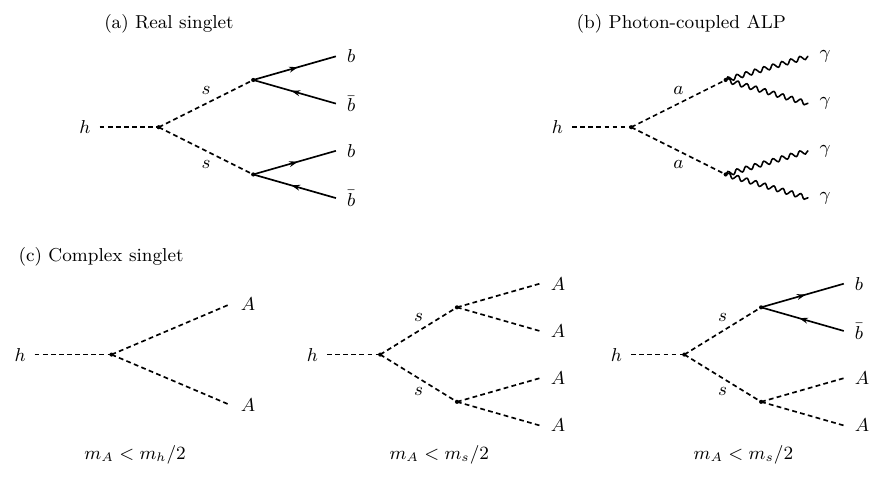}
\caption{Representative exotic Higgs decays in the three models. (a) The real scalar gives predominantly $h\to ss\to4b$ over the requested mass range, with smaller mixed channels obtained by replacing one $b\bar b$ pair by $\tau^+\tau^-$ or $\mu^+\mu^-$. (b) The photon-coupled ALP gives $h\to aa\to4\gamma$. (c) The complex scalar permits direct invisible, fully invisible cascade, and mixed visible--invisible decays through the stable state $A$, with its mass thresholds indicated. It also permits the visible cascade in (a). Pair production requires $m_s<m_h/2$ or $m_a<m_h/2$.}
\label{fig:higgs-decay-topologies}
\end{figure}

The real singlet couples through a Higgs portal and mixes with the neutral Higgs field. The mixing angle $\theta$ controls the couplings of the light mass eigenstate $s$ to SM particles and hence its lifetime, while the exotic width $h\to ss$ also depends on scalar self-interactions. The daughter inherits Higgs-like, mass-proportional fermion couplings. Over the requested mass interval, $b\bar b$ dominates its decays, with smaller $\tau^+\tau^-$ and $c\bar c$ branches and a much rarer muon mode. The leading Higgs cascade is consequently $4b$, as illustrated in \cref{fig:higgs-decay-topologies}(a), although the smaller $2b2\tau$ and $2b2\mu$ branches can be experimentally useful~\cite{Curtin:2013fra}. Reducing the mixing suppresses the daughter widths and can invalidate the prompt-decay assumption without closing Higgs production of the pair.

\paragraph*{The complex scalar singlet}
\label{sec:complex-singlet}

The complex singlet contains a CP-even state $s$ that mixes with the Higgs and a stable CP-odd state $A$. The potential correlates the couplings for $h\to ss$, direct invisible decay $h\to AA$, and daughter decay $s\to AA$; with $m_h$ and the electroweak vacuum expectation value fixed, the masses $m_s$, $m_A$, mixing angle $\theta$, and singlet vacuum expectation value $v_s$ determine these interactions~\cite{Kannike:2019softsinglet}.

The visible decays of $s$ inherit the real-singlet pattern, while an open $s\to AA$ channel competes with their mixing-suppressed widths. For $m_A<m_s/2$, the invisible width can dominate, giving predominantly invisible $h\to ss\to4A$ decays, together with direct $h\to AA$. For $m_s/2<m_A<m_h/2$, the daughter instead decays visibly, predominantly to $b\bar b$, while direct invisible Higgs decay remains open. For $m_A>m_h/2$, both invisible two-body channels are closed and the visible cascades can resemble those of the real singlet. In each regime, the Higgs branching fractions use the total width including both $h\to ss$ and $h\to AA$ whenever open.

Defining $B_A=\mathrm{BR}(s\to AA)$ and retaining prompt, narrow $s$ cascades, the fully invisible contribution is
\begin{equation}
\mathcal B_{\rm inv}=\mathrm{BR}(h\to AA)+\mathrm{BR}(h\to ss)B_A^2,
\label{eq:complex-invisible}
\end{equation}
as illustrated in \cref{fig:higgs-decay-topologies}(c). The visible $h\to ss$ cascades carry the factor $(1-B_A)^2$, retaining the $4b$, $2b2\tau$, and $2b2\mu$ hierarchy. When visible and invisible daughter decays compete, the mixed branch has probability $2B_A(1-B_A)$ and produces primarily $2b+\not\!p_T$. The relative importance of visible, mixed, and invisible searches therefore changes with the same parameters that determine the decay predictions.

\paragraph*{The photon-coupled ALP}
\label{sec:photon-alp}

The ALP benchmark couples to the Higgs through the derivative portal $(\partial a)^2H^\dagger H$ and decays predominantly through the photon interaction $aF_{\mu\nu}\widetilde F^{\mu\nu}$~\cite{Bauer:2017collideralp,Bauer:2022rwf}. The portal coefficient $c_H/\Lambda^2$ controls $h\to aa$, while the independent photon coupling $g_{a\gamma\gamma}$ controls the daughter lifetime. With $\mathrm{BR}(a\to\gamma\gamma)\simeq1$, the proper decay length scales as $c\tau_a\propto(g_{a\gamma\gamma}^2m_a^3)^{-1}$ and can vary at fixed exotic Higgs branching fraction. The effective-theory conventions and widths are given in \cref{app:alp-relations}.

Prompt decays give the $4\gamma$ cascade in \cref{fig:higgs-decay-topologies}(b), with two diphoton resonances at $m_a$ and a combined invariant mass at $m_h$. Smaller photon couplings produce displaced decays or, for sufficiently long lifetimes, missing momentum when an ALP escapes the detector. Within the prompt region, the mass-dependent photon separation and momentum distributions determine how efficiently the four photons pass isolation and selection requirements.

\begin{figure}[t]
\centering
\includegraphics[width=\textwidth]{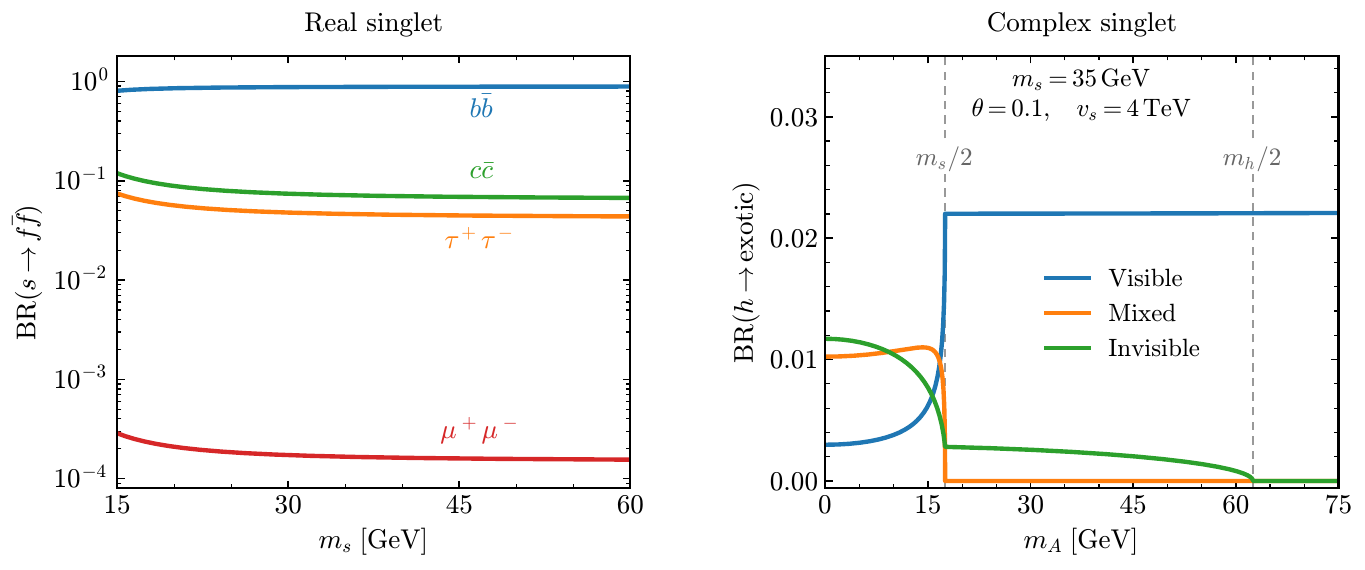}
\caption{Scalar branching fractions illustrating the visible and invisible decay regimes. Left: Real-scalar daughter branching fractions as a function of $m_s$. Right: Complex-scalar Higgs branching fractions as a function of $m_A$, with $m_s=35\,\mathrm{GeV}$, $\theta=0.1$, and $v_s=4\,\mathrm{TeV}$. Visible and mixed channels have two or one visibly decaying daughters in $h\to ss$, respectively; invisible decays include $h\to AA$ and $h\to ss\to4A$. Dashed lines mark the closure of $s\to AA$ and $h\to AA$. Note that all right-panel fractions use the total Higgs width, including mixing-suppressed SM decays with $\Gamma_h^{\rm SM}=4.07\,\mathrm{MeV}$. The illustration retains tree-level fermionic daughter widths with fixed quark masses and the two-body Higgs decays $h\to ss,AA$, omitting QCD corrections, loop-induced daughter channels, and additional multibody Higgs decays.}
\label{fig:scalar-branching}
\end{figure}

\paragraph*{LHC signatures}
\label{sec:higgs-signatures}

The decay topologies in \cref{fig:higgs-decay-topologies} translate into different LHC searches. For a narrow, promptly decaying daughter with branching fractions $\mathcal{B}_i$ and $\mathcal{B}_j$, a pair of distinct decay modes has probability $2\mathcal{B}_i\mathcal{B}_j$, while two identical modes have probability $\mathcal{B}_i^2$. For example, the real-singlet cascade has
\begin{equation}
\mathcal B_{4b}=\mathcal B_{ss}\mathcal{B}_b^2,\qquad
\mathcal B_{2b2\tau}=2\mathcal B_{ss}\mathcal{B}_b\mathcal{B}_\tau,\qquad
\mathcal B_{2b2\mu}=2\mathcal B_{ss}\mathcal{B}_b\mathcal{B}_\mu,
\label{eq:higgs-visible-cascades}
\end{equation}
where $\mathcal B_{ss}=\mathrm{BR}(h\to ss)$ and $\mathcal{B}_f=\mathrm{BR}(s\to f\bar f)$. The scalar branching patterns are illustrated in \cref{fig:scalar-branching}. Their experimental interpretation differs across the three models:
\begingroup
\clubpenalty=10000
\begin{itemize}
\item \textbf{Real singlet:} The dominant $4b$ cascade encounters substantial multijet backgrounds and depends on the available trigger and Higgs production category. The $2b2\tau$ channel trades part of that rate for a different background composition, while $2b2\mu$ sacrifices considerably more rate but supplies a narrow dimuon invariant-mass resonance. Comparing their sensitivity requires selections and background estimates for each channel.
\item \textbf{Complex singlet:} Mixed decays combine a visible daughter resonance with missing transverse momentum. Fully invisible Higgs decays require a recoil such as vector-boson-fusion jets or an associated vector boson to identify the event, leading to different production categories and selections from the visible searches.
\item \textbf{Photon-coupled ALP:} The prompt $4\gamma$ cascade permits invariant-mass selections on both diphoton candidates and the four-photon system. The signal efficiency and surviving backgrounds depend on these selections together with the photon separation, isolation, and momentum requirements.
\end{itemize}
\endgroup

For a final state $F$, the yield relation of \cref{eq:yield} becomes
\begin{equation}
N_F=\mathcal L_{\rm int}\sum_p\sigma_p(pp\to h)\,
\mathcal B(h\to F)\,(A\epsilon)_{pF},
\label{eq:higgs-channel-yield}
\end{equation}
where $p$ labels Higgs production modes and $(A\epsilon)_{pF}$ includes acceptance, reconstruction, and selection. Mixing in the real- and complex-singlet models rescales the Higgs couplings to SM particles by $\cos\theta$, suppressing the Higgs production rates by $\cos^2\theta$ at leading order, while the ALP benchmark introduces an additional decay channel and retains the SM couplings and production rates. For finite daughter lifetimes, the response includes the probability $P(\ell<L)=1-\exp[-L/(\beta\gamma c\tau)]$ of decay within a path length $L$, averaged over the simulated boosts and trajectories for the relevant detector geometry and prompt-decay requirements.

Estimating sensitivity requires the expected background yields after event selection and a specified statistical treatment for each channel. Projecting to the HL-LHC additionally requires assumptions about the change in collision energy, selection efficiencies, and systematic uncertainties.

\paragraph*{Existing experimental constraints}
\label{sec:higgs-constraints}

Measurements of the observed Higgs channels constrain changes to its couplings and additional decay modes through their combined effects on production rates and branching fractions into SM final states. If the Higgs couplings to SM particles are rescaled by a common factor $\kappa$, with no additional production contribution, the signal strength $\mu$, defined as the production rate times branching fraction relative to its SM prediction, obeys
\begin{equation}
\mu=\kappa^2(1-\mathcal B_{\rm exotic}),
\label{eq:higgs-signal-strength}
\end{equation}
with $\kappa=\cos\theta$ for the real- and complex-scalar models and $\kappa=1$ for the ALP benchmark. As a Run-2 reference, the ATLAS coupling analysis gives a 95\% confidence-level upper limit of 0.12 on undetected non-SM decays in its fit allowing additional widths and imposing $\kappa_V\leq1$~\cite{ATLAS:2022vkf}. Under these assumptions, the fit constrains the combined undetected width contributed by the exotic channels.

Dedicated searches constrain more specific combinations:
\begin{itemize}
\item \textbf{Visible scalar decays:} The ATLAS $2b2\mu$ analysis with $139\,\mathrm{fb}^{-1}$ reports observed limits of $(0.2$--$4.0)\times10^{-4}$ on the cascade branching fraction over daughter masses of 16--62 GeV~\cite{ATLAS:2021hbr}. Translating such a result to $\mathcal B_{ss}$ requires the factor $2\mathcal{B}_b\mathcal{B}_\mu$, the Higgs production rate, and a check that the reference signal acceptance applies to the scalar model.
\item \textbf{Invisible Higgs decays:} The ATLAS combination of invisible searches gives $\mathcal B_{\rm inv}<0.107$ at 95\% confidence level for SM Higgs production, using Run-2 data together with Run-1 results~\cite{ATLAS:2023tkt}; in the complex-scalar model this tests \cref{eq:complex-invisible}, accounting for the $\cos^2\theta$ suppression of the Higgs production rate.
\item \textbf{Four-photon decays:} For prompt decays in the stated mass range, the dedicated ATLAS four-photon search constrains $\mathrm{BR}(h\to aa)\mathrm{BR}(a\to\gamma\gamma)^2$ to approximately $(0.8$--$2.6)\times10^{-5}$ at 95\% confidence level, assuming SM Higgs production~\cite{ATLAS:2023ian}. The dedicated search therefore constrains this channel much more strongly than the inclusive Higgs-property measurements. Reducing the photon coupling changes the decay acceptance and requires the corresponding lifetime-dependent limits; the same publication includes a search for displaced decays. Direct ALP production constrains the photon coupling $g_{a\gamma\gamma}$, while the exotic Higgs decay rate depends on the independent portal coefficient~\cite{Bauer:2017collideralp}.
\end{itemize}

Applying dark-matter constraints to the stable state $A$ additionally requires specifying its cosmological abundance and production history.

Answering the task prompt requires combining the decay predictions with these constraints to determine the allowed exotic Higgs branching fractions across parameter space. The resulting signal rates identify channels for which event selections and background estimates are needed to assess sensitivity at ATLAS and project to the HL-LHC. Comparing their accessible signatures then addresses what could distinguish the models, including regions where the real- and complex-scalar models give indistinguishable visible signals. As this comparison develops, changes in the daughter branching fractions or lifetimes can require different searches and acceptance calculations. The following subsections describe how Phenomaton organizes these calculations, using one campaign trial execution to illustrate the design; \cref{sec:evaluation} examines the resulting investigations across repeated trials.

\subsection{Tool curation and reusable capabilities}
\label{sec:tool-curation}

Tool-constrained agentic programming builds on a library of validated scientific tools whose implementations and checks can be reused across investigations. Given such a library, the calculations outlined above draw on different computational capabilities, with any individual calculation requiring only a subset of the available tools. Tool-constrained agentic programming therefore requires a choice about how these capabilities enter the agent's context and who selects them. Tools and skills can be supplied in advance or acquired during execution, with the calculations performed by a single agent or distributed across a team. These choices lead to several possible arrangements:

\begin{itemize}
\setlength{\itemsep}{8pt}
\item
\textbf{Broad initial availability:} The most direct arrangement makes the entire toolkit available to a single agent. For a modest collection of tools, this allows the agent to move between calculations without acquiring additional capabilities or coordinating with other agents. Eagerly including every interface in the model context becomes less attractive as the collection grows, since the descriptions of unrelated operations occupy context alongside the scientific work.

\par
\begin{center}
\includegraphics[width=0.8\linewidth]{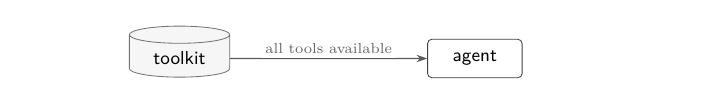}
\end{center}

\item
\textbf{Manual curation:} Alternatively, the phenomenologist can prepare a task-specific \emph{loadout}, comprising the tools and skills appropriate to the intended calculation. Manual curation is natural for a familiar calculation or established workflow, where the relevant capabilities can be identified before execution. Manual curation can also extend to a team, with each agent given a predetermined role and tool loadout. Such arrangements encode useful knowledge about how a recurring task should be performed; extending them to less familiar investigations requires the phenomenologist to anticipate additional calculations and revise the supplied capabilities or division of work.

\par
\begin{center}
\includegraphics[width=0.8\linewidth]{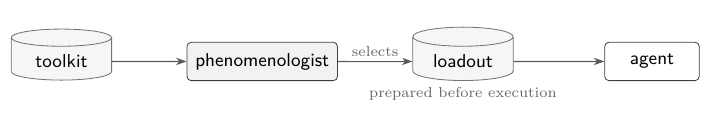}
\end{center}

\item
\textbf{Dynamic curation for one executing agent:} Capability selection can itself be assigned to an agent. Given a catalogue describing the available capabilities, the agent can acquire those required for its next calculation, either for its own use or for a worker configured to carry out a particular assignment. This arrangement is useful when the required operations are not known in advance, but the investigation can still be conducted within one executing agent's context. For example, an agent beginning with scalar decay calculations may subsequently acquire literature and experimental-response tools to investigate the signatures implied by those decays.

\par
\begin{center}
\includegraphics[width=0.8\linewidth]{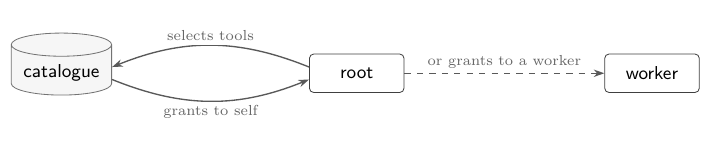}
\end{center}

\item
\textbf{Dynamic curation across a team:} A further choice is to let the agent construct the division of work as well as the loadouts. Model calculations that can proceed separately may be assigned to different workers, while a shared constraint analysis or sensitivity calculation can remain with another. Additional workers may be created when a new channel warrants investigation or a result requires a separate review. This provides a means of separating specialized contexts and conducting independent assignments concurrently, while introducing the need to communicate assumptions, coordinate dependent calculations, and reconcile the returned results. Its usefulness consequently depends on the structure and extent of the investigation.

\par
\begin{center}
\includegraphics[width=0.8\linewidth]{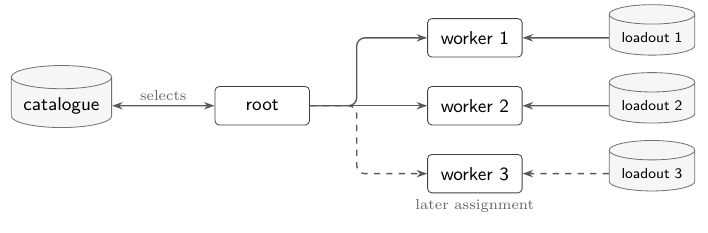}
\end{center}

\end{itemize}

In Phenomaton, \hylo{} and \textsc{ToolBase}~\cite{toolbase} expose capability assignment through tools. The \texttt{root} can acquire capabilities for itself through \textsf{GrantToolkits}, select a worker's initial loadout through \textsf{Spawn}, and expand that loadout as the work develops. Workers can request additional capabilities through \textsf{RequestToolkits}. Agent creation is itself a tool call, allowing the running program to construct and coordinate further agents. Taking inspiration from functional programming, we refer to this construction and composition of agents as callable computational components as \emph{agentic functional programming}. Scientific tools can be reused across these arrangements, allowing their implementations and checks to accumulate even as the agents and their organization change~\cite{Menzo:2026harness}.

The appropriate degree of prescription depends on how much of the investigation can be anticipated. Fixed assignments suit established analyses, while unfamiliar problems and ongoing exchanges with a phenomenologist can require changes in both capabilities and the division of work. The evaluations in \cref{sec:evaluation} prescribe solo or team execution while leaving tool selection and, for teams, worker creation and assignments to the agents. Choosing when to delegate is a further decision that could be assigned to the \texttt{root}; the present comparison examines the two policies separately.

We illustrate these mechanisms through trial \textsf{CT2} (Codex team, second repetition), selected from the full campaign described in \cref{sec:evaluation}~\cite{Trace:CT2:organization}. Here we follow the development of its calculations and agent assignments in detail; \cref{sec:evaluation} examines the results of the campaign at the ensemble level. The available HEPTAPOD capabilities cover model construction, analytic calculations, event generation, experimental response and analysis, literature and data retrieval, and scientific records. These tools are organized into \emph{bundles}, collections of related tools that the \texttt{root} can acquire or assign together as the investigation develops; Appendix~\ref{app:system} lists the grantable bundles and their functions in \cref{tab:capabilities}.

\subsection{Scientific direction and execution}
\label{sec:execution}

\begin{figure}[t]
\centering
\includegraphics[width=0.75\textwidth]{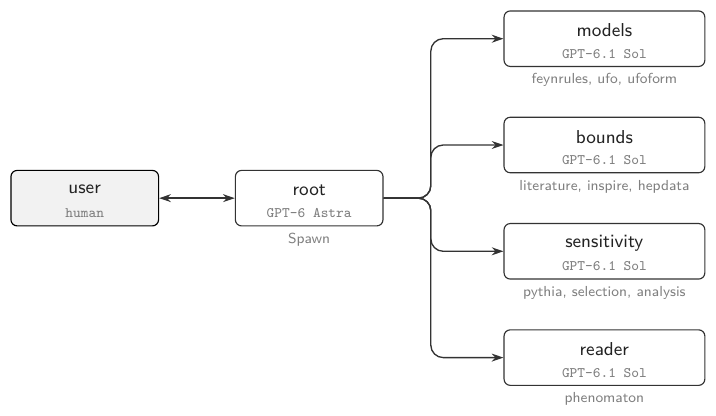}
\caption{Agent hierarchy in \textsf{CT2}, the second Codex team trial. The user supplies the initial request to the \texttt{root}, which spawns the four workers shown. Cards identify the agents and their assigned LLMs; labels beneath the workers list selected tool bundles. The \texttt{reader} received Phenomaton capabilities to review the assembled note~\cite{Trace:CT2:organization}.}
\label{fig:agent-trajectory}
\end{figure}

The root retains responsibility for the scientific question $\mathcal Q$, the shared assumptions, and the developing procedure $\mathcal P$, whether it performs the calculations directly or assigns them to workers. In an ongoing exchange, a phenomenologist can inspect intermediate results and redirect the calculation; the root can then retain applicable results and repeat the affected parts of $\mathcal P$.

The root organizes delegated work into scientific assignments, supplying each worker with the context and capabilities required for its calculation. The division can follow the classes of calculations described in \cref{sec:construction}, with separate workers responsible for predictions, constraints, and sensitivity, or combine calculations whose assumptions and intermediate results are closely connected. In the working example, keeping the three models with one \texttt{models} worker provided a common treatment of their conventions and predictions, while constraints and sensitivity were assigned separately, as illustrated in \cref{fig:agent-trajectory}~\cite{Trace:CT2:organization}.

The root can establish common conventions and assign responsibility for shared artifacts, with workers returning results together with their supporting files and checks. In the illustrated execution, shared model conventions supported the comparison of predictions, while the root relayed experimental inputs to the sensitivity worker as they became available. Detailed calculations remained in the worker contexts and retained artifacts~\cite{Trace:CT2:organization}.

\begin{figure}[t]
\centering
\includegraphics[width=\textwidth]{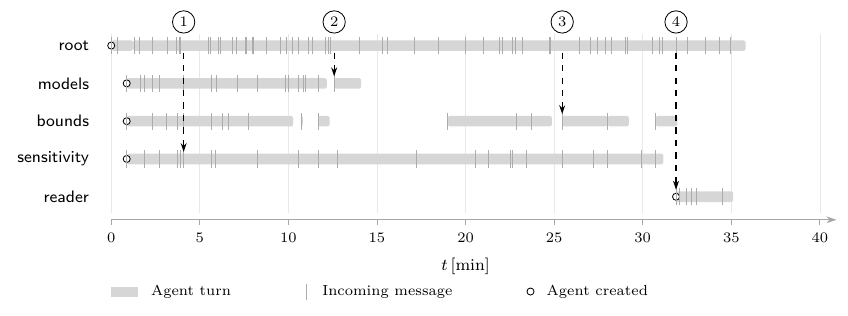}
\caption{Execution timeline of \textsf{CT2}, whose hierarchy is shown in \cref{fig:agent-trajectory}. Time is measured from creation of the \texttt{root}. Open circles mark agent creation, bars show recorded turns including tool execution and waiting, and ticks mark incoming messages at their send times. The numbered arrows highlight messages from the \texttt{root} that (1) relay experimental inputs to \texttt{sensitivity}, (2) request a check of inferred parameter bounds from \texttt{models}, (3) assign an independent sensitivity audit to \texttt{bounds}, and (4) request review of the assembled note from the newly created \texttt{reader}. Message timestamps do not indicate when the recipient read them~\cite{Trace:CT2:organization}.}
\label{fig:agent-timeline}
\end{figure}

The timeline in \cref{fig:agent-timeline} shows how assignments evolved: the \texttt{models} worker was asked to check the root's inferred parameter bounds, the bounds worker was reassigned to audit the sensitivity calculations, and a reader was later created to review the assembled note. Scientific responsibilities thus changed within the existing hierarchy as well as through its expansion~\cite{Trace:CT2:organization}.

\subsection{Realizing a phenomenological assay}
\label{sec:procedure}

Phenomaton's assay instructions organize the investigation around the predictions, constraints, and sensitivity calculations described in \cref{sec:construction}. These calculations share model parameters and experimental assumptions, with their results determining which channels and parameter regions warrant further investigation. We refer to their coordinated assessment within a specified scope as a \emph{phenomenological assay}.

\subsubsection{Model construction and predictions}

The comparison requires decay predictions with consistent model conventions and a common Higgs production normalization. HEPTAPOD exposes model construction through FeynRules, with UFO export and checks of the resulting interactions~\cite{Alloul:2014feynrules,Menzo:2025heptapod}. In the illustrated execution, the \texttt{models} worker implemented the three models, performed the FeynRules consistency checks, and compared selected UFO couplings with independent expectations at multiple parameter points. For the ALP model, these checks covered the $haa$, $hhaa$, and $a\gamma\gamma$ interactions, testing their analytic coefficients at nonzero couplings and their disappearance when the portal and photon couplings were set to zero. FORM-backed rate calculations checked the relevant two-body widths against analytic expressions~\cite{Menzo:2026diagrammatica}, supplying branching fractions and lifetimes together with the relations among the complex-scalar decay channels~\cite{Trace:CT2:models}.

Interestingly, after the model checks, the \texttt{root} agent noted that using pole rather than running quark masses could substantially alter the predicted scalar branching fractions and requested running-mass and QCD corrections to the decay widths.\footnote{The usual perturbative prescription evaluates the quark Yukawa coupling using the running $\overline{\mathrm{MS}}$ mass at a scale $\mu\simeq m_s$ and includes the remaining QCD corrections to the decay width. For a Higgs-mixed scalar, away from the quark threshold~\cite{Djouadi:2005gi},
\[
\Gamma(s\to q\bar q)\simeq
\sin^2\theta\,\frac{3m_s\,\overline m_q^{\,2}(m_s)}{8\pi v^2}
\left[1+\frac{17}{3}\frac{\alpha_s(m_s)}{\pi}+\cdots\right],
\]
neglecting quark-mass effects in the phase space. The running mass absorbs large logarithms, while the bracket contains additional QCD corrections (from virtual gluon exchange and real gluon emission, combined in the inclusive decay width). Note that the relevant scale is the decaying scalar's mass, rather than the parent Higgs mass.} Changes to the dominant $b\bar b$ width also affect the smaller leptonic branching fractions through the total width, propagating into the visible-channel sensitivity estimates. The worker constructed an approximate corrected curve from published formulas and compared it with branching fractions at 50--60~GeV digitized by the \texttt{bounds} worker from Fig.~2 of the original HDECAY publication~\cite{Djouadi:1997yw}, retaining the discrepancies and missing corrections as limitations of the prediction~\cite{Trace:CT2:models}.

\subsubsection{Existing experimental constraints}

Applying the published constraints discussed in \cref{sec:higgs-constraints} requires checking their production, decay, and acceptance assumptions against the model. In the $2b2\mu$ comparison, the \texttt{bounds} worker retrieved the published curves with and without the boosted-decision-tree selection. The \texttt{root} selected the curve without that selection for the sensitivity worker because the BDT was trained for the pseudoscalar signal, whereas the publication provided the non-BDT limits to facilitate interpretations with different CP properties. To translate the cascade limit into a bound on $\mathrm{BR}(h\to ss)$, the note accounted for the probability $2\mathcal{B}_b\mathcal{B}_\mu$ that one scalar decays to $b\bar b$ and the other to $\mu^+\mu^-$, together with the $\cos^2\theta$ suppression of Higgs production relative to the published SM normalization. This conversion still required checking the scalar signal acceptance under the experimental selections, which the note retained as unresolved~\cite{Trace:CT2:constraints}.

\subsubsection{Experimental response and sensitivity}
\label{sec:assay-response}

To test the acceptance assumptions in its initial yield estimates, the \texttt{sensitivity} worker generated Pythia samples with explicit selections for the photon and scalar channels~\cite{Bierlich:2022pfr}. Built-in forced Higgs decays supplied kinematic samples for the acceptance calculation, while the model calculations supplied the branching-fraction normalization separately. Using these inputs together requires the samples to reproduce the production and decay kinematics relevant to the selections. An audit of the generated masses revealed that the built-in Pythia particles used to represent the new states retained broad default widths, despite settings intended to restrict their mass windows. The worker withdrew the preliminary four-photon sensitivity estimate and regenerated the samples with narrow widths, checking the simulated daughter masses before recalculating the acceptances~\cite{Trace:CT2:width-correction}. The resulting sensitivity curves distinguish simulated mass points from interpolated efficiency estimates~\cite{Trace:CT2:acceptance}.

Versioned experiment entries provide exposure, response assumptions, and available background information to HEPTAPOD's screening operations. In the illustrated execution, incomplete background coverage led the worker to supplement these inputs with dedicated multiphoton event generation and to retain explicit residual-background assumptions and alternative scenarios in the sensitivity estimates~\cite{Trace:CT2:acceptance}.

Following \cref{eq:higgs-channel-yield}, the worker combined the simulated selection efficiencies with Higgs production rates, integrated luminosity, and assumed detector-response factors to obtain the selected signal yield per unit cascade branching fraction. It used \textsf{LimitFromYields} to calculate expected 95\% $\mathrm{CL}_s$ limits on the selected signal count for the specified backgrounds and uncertainties, then divided by this yield normalization to obtain cascade branching-fraction limits. The scalar-channel results were further converted to limits on $\mathrm{BR}(h\to ss)$ using the daughter branching fractions from the model calculations~\cite{Trace:CT2:acceptance}.

\subsection{Scientific records and review}
\label{sec:records}

Phenomaton retains scientific artifacts together with an execution trace connecting them to the operations that produced them. Model and parameter files specify the theory, run cards and retained scripts specify calculations, and numerical outputs and primary sources support the results. The trace records scientific assignments, tool grants, calls, arguments, and returned outputs, with software versions retained alongside the computational dependencies~\cite{SoftwareCitationPrinciples}. \textsc{ToolTrace}~\cite{Menzo:ToolTrace} provides an offline interface for inspecting the agent hierarchy and following calls to their associated files, continuing HEPTAPOD's use of persistent artifacts and structured metadata~\cite{Menzo:2025heptapod}. The delivered investigation includes the intermediate calculations and execution record needed to examine how its conclusions were obtained~\cite{Menzo:2026harness}.

Sessions can be exported with their scientific artifacts and execution metadata, allowing an investigation to be shared with collaborators or attached as supplementary material to a publication. In this paper, we use \textsc{ToolTrace} records as a means of citing scientific agentic work, identifying particular exchanges, calculations, and files within the exported sessions. A reader can follow the reported result back to its supporting work, including checks and unresolved assumptions retained during execution.

The note-building tools assemble the results, supporting calculations, sources, and unresolved checks into a scientific account, with automated checks of the document's structure and references.

\section{Phenomenological evaluations}
\label{sec:evaluation}
\label{sec:results}

We evaluate Phenomaton through repeated executions of the working example, using the resulting scientific records to examine how well the investigations address the request and why their conclusions differ. This case-study evaluation resolves choices and revisions behind the reported answers; establishing a benchmark for broader comparisons would require a defined task collection and validated assessment criteria accommodating different admissible approaches, as discussed in HEPTABench~\cite{Menzo:2026heptabench}.

\subsection{Evaluation design and scope}
\label{sec:protocol}

By asking for simple selections and rough backgrounds, the prompt in \cref{sec:working-example} leaves room for an approximate investigation that a phenomenologist could use to judge whether a more detailed study is worthwhile. At this stage, we would expect the sensitivity estimates to fall within roughly an order of magnitude of a detailed experimental result, with enough understanding of the decay patterns and existing constraints to explain which channels look promising and why. For a phenomenologist building on the study, the output should also identify relevant directions for further investigation and flag assumptions, incomplete calculations, or other limitations that the agent recognizes in its own work.

A phenomenological investigation can be carried out by a single agent dynamically acquiring the tools it needs, or by a team whose agents and tool assignments are constructed during execution, following the arrangements described in \cref{sec:tool-curation}. We compare these arrangements to examine what delegation contributes to the scientific work and whether explicit assignments and exchanges make the calculations and their review easier to follow. Every execution receives the same request, scientific guidance, skills, and grantable HEPTAPOD collection listed in \cref{tab:capabilities} of Appendix~\ref{app:system}, with instructions supplied in context specifying how work and checks should be organized:
\begin{itemize}
\item \textbf{Solo:} Delegation is disabled and the \texttt{root} acquires tools for its own calculations. It prepares the scientific note and is instructed to check calculations through additional methods within its own execution.
\item \textbf{Team:} The \texttt{root} is instructed to delegate substantive calculations and arrange checks by other workers. No particular agent configuration is supplied; the \texttt{root} decides when to create workers, what work to assign them, and which tool loadouts they receive, while retaining the ability to acquire tools for its own inspection and checks.
\end{itemize}
Each investigation proceeds from the initial request without further scientific steering from the user.

We run both arrangements using two coding-agent harnesses and model assignments, with worker assignments applying to team runs:
\begin{itemize}
\item \textbf{Codex:} GPT-6 Astra serves as the \texttt{root}, with GPT-6.1 Sol assigned to workers.
\item \textbf{Claude Code:} Claude Opus 5.5 serves as the \texttt{root}, with Claude Sonnet 5.5 assigned to scientific workers.
\end{itemize}
We repeat the investigation three times for each solo/team and engine combination, producing twelve studies in total. We identify the repetitions as \textsf{CS1}--\textsf{CS3} and \textsf{CT1}--\textsf{CT3} for Codex solo and team runs, and \textsf{CCS1}--\textsf{CCS3} and \textsf{CCT1}--\textsf{CCT3} for Claude Code solo and team runs. Citations to execution records identify the trial and the messages or tool calls supporting the observation. Appendix~\ref{app:system} gives the software versions, delegation limits, and execution records. Thirty trials of five focused requests in \cref{app:assistant} separately examine quantitative assistance within a single exchange; sustained interaction with a phenomenologist was not evaluated.

Finally, we restrict access to several published direct-search papers, including the ATLAS four-photon search~\cite{ATLAS:2023ian}. This requires the agents to construct a sensitivity estimate without using the published limit as an input. We do, however, allow access to the ATLAS $b\bar b\mu^+\mu^-$ and invisible-Higgs results~\cite{ATLAS:2021hbr,ATLAS:2023tkt} for interpreting constraints and calibrating estimates. Appendix~\ref{sec:information} details the retrieval restrictions.

\subsection{Overview of the results}
\label{sec:campaign}

Across both engines and execution arrangements, Phenomaton developed the request into substantial preliminary phenomenological studies, carrying the investigation from model predictions through event simulation to quantitative estimates of experimental sensitivity. These trials provide a concrete realization of phenomenology as a stochastic program, as developed in \cref{sec:conceptual}, translating a natural-language request into an investigation whose calculations and control flow develop during execution. Both solo and team configurations supported this progression without further scientific steering from the user, dynamically acquiring capabilities as intended, with solo agents selecting their own tools and team roots spawning workers and assigning tool and skill loadouts as the investigation developed~\cite{Trace:CS1:record,Trace:CS2:record,Trace:CS3:record,Trace:CT1:record,Trace:CT2:record,Trace:CT3:record,Trace:CCS1:record,Trace:CCS2:record,Trace:CCS3:record,Trace:CCT1:record,Trace:CCT2:record,Trace:CCT3:record}.

The studies recovered the principal decay patterns described in \cref{sec:higgs-models} and used them to investigate how the experimental signatures change across the model parameters. Across the trials, the agents correctly traced how the independent ALP couplings control Higgs decays and the daughter lifetime, and how opening $s\to AA$ shifts the complex-scalar signal between visible and invisible channels. The sensitivity estimates repeatedly favored the four-photon channel at smaller exotic Higgs branching fractions than the visible scalar channels, for which the agents commonly pursued $b\bar b\mu^+\mu^-$, exploiting the cleaner muon signature despite its small daughter branching fraction. Together with the translated experimental constraints, these calculations supplied the initial assessment of experimental prospects sought in \cref{sec:protocol}. The agents also identified $4b$ and $2b2\tau$ final states as relevant alternatives, with several studies pursuing simulations and approximate sensitivity estimates. Several notes explicitly flagged limitations in these calculations and suggested further work, providing a starting point for a phenomenologist to extend the investigation. Model discrimination remained qualitative. \Cref{tab:scientific-coverage} records the coverage of each study~\cite{Trace:CS1:record,Trace:CS2:record,Trace:CS3:record,Trace:CT1:record,Trace:CT2:record,Trace:CT3:record,Trace:CCS1:record,Trace:CCS2:record,Trace:CCS3:record,Trace:CCT1:record,Trace:CCT2:record,Trace:CCT3:record}.

For this task, solo and team configurations produced broadly comparable scientific coverage and sensitivity estimates (\cref{sec:higgs}).\footnote{Without an explicit metric for this comparison, I would nevertheless describe the team investigations as feeling ``richer,'' particularly in their documented exchanges and scrutiny of intermediate results.} Both arrangements identified problems through checks, while team runs additionally included explicit exchanges in which a separate reader challenged results and prompted revisions to calculations and conclusions. These examples are examined in \cref{sec:synthesis}, together with errors that survived review; whether delegation reduces the human verification effort remains to be measured.

\subsection{Sensitivity estimates and analysis choices}
\label{sec:higgs}

The quantitative estimates test whether the constructed investigations supply a useful first assessment of experimental sensitivity. We compare the four-photon results with the ATLAS analysis excluded from retrieval, then examine how the agents used accessible scalar and invisible-Higgs results and projected sensitivity to higher luminosity.

\paragraph*{Constructed four-photon sensitivities}

\begin{figure}[!t]
\centering\includegraphics[width=\linewidth]{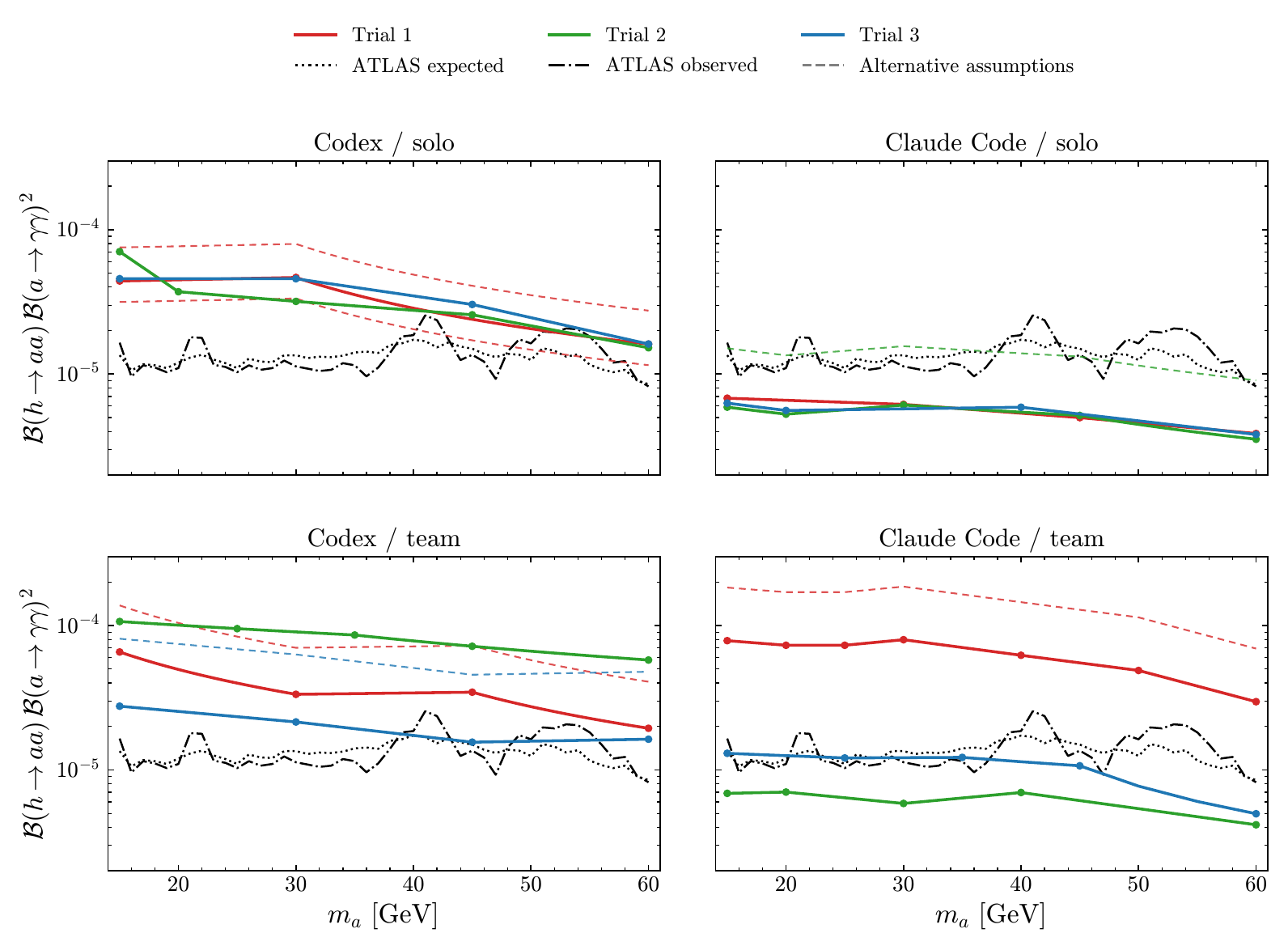}
\caption{Expected 95\% confidence-level limits on $\mathcal B(h\to aa)\mathcal B(a\to\gamma\gamma)^2$ from the twelve trials, grouped by engine and solo/team configuration, at 13~TeV and $139\,\mathrm{fb}^{-1}$. Colors identify repetitions within each configuration. Solid lines show or interpolate the reported estimates; markers denote simulated mass points, including those with smoothed final efficiencies. Dashed lines show alternative background assumptions. Black curves give the ATLAS expected and observed limits at $140\,\mathrm{fb}^{-1}$ from the numerical release for Fig.~8 of Ref.~\cite{ATLAS:2023ian}. The comparison retains each analysis's production, selection, detector-response, and background assumptions~\cite{Trace:CS1:record,Trace:CS2:record,Trace:CS3:record,Trace:CT1:record,Trace:CT2:record,Trace:CT3:record,Trace:CCS1:record,Trace:CCS2:record,Trace:CCS3:record,Trace:CCT1:record,Trace:CCT2:record,Trace:CCT3:record}.}
\label{fig:eval-photons}
\end{figure}

\Cref{fig:eval-photons} compares the reported expected limits on $\mathcal B(h\to aa)\mathcal B(a\to\gamma\gamma)^2$ with the ATLAS expected sensitivity; the observed limit is included to show the experimental exclusion~\cite{ATLAS:2023ian}. The investigations recovered the experimental sensitivity scale at the reference mass $m_a=30\,\mathrm{GeV}$, where the twelve nominal estimates range from $5.7\times10^{-6}$ to $9.0\times10^{-5}$ compared with the ATLAS expected limit of $1.35\times10^{-5}$. All lie within the order-of-magnitude scope set in \cref{sec:protocol} at this point, with values between retained mass points interpolated for the comparison. This agreement supports their use as preliminary estimates, while the spread motivates examining the approximations behind the selected signal and background yields.

Within each engine, repeated solo estimates cluster more closely than the team estimates. The Claude Code solos are near $6\times10^{-6}$ at 30~GeV, while the Codex solos span $3.2$--$4.7\times10^{-5}$, giving relatively consistent estimates on opposite sides of the experimental expectation~\cite{Trace:CS1:record,Trace:CS2:record,Trace:CS3:record,Trace:CCS1:record,Trace:CCS2:record,Trace:CCS3:record}. The team ranges are wider, approximately $5.9\times10^{-6}$--$8.0\times10^{-5}$ for Claude Code and $2.1$--$9.0\times10^{-5}$ for Codex~\cite{Trace:CT1:record,Trace:CT2:record,Trace:CT3:record,Trace:CCT1:record,Trace:CCT2:record,Trace:CCT3:record}. At this mass, the solo estimates were more consistent within each engine, although neither execution arrangement gave uniformly closer agreement with ATLAS.

\begin{figure}[t]
\centering
\includegraphics[width=0.78\linewidth]{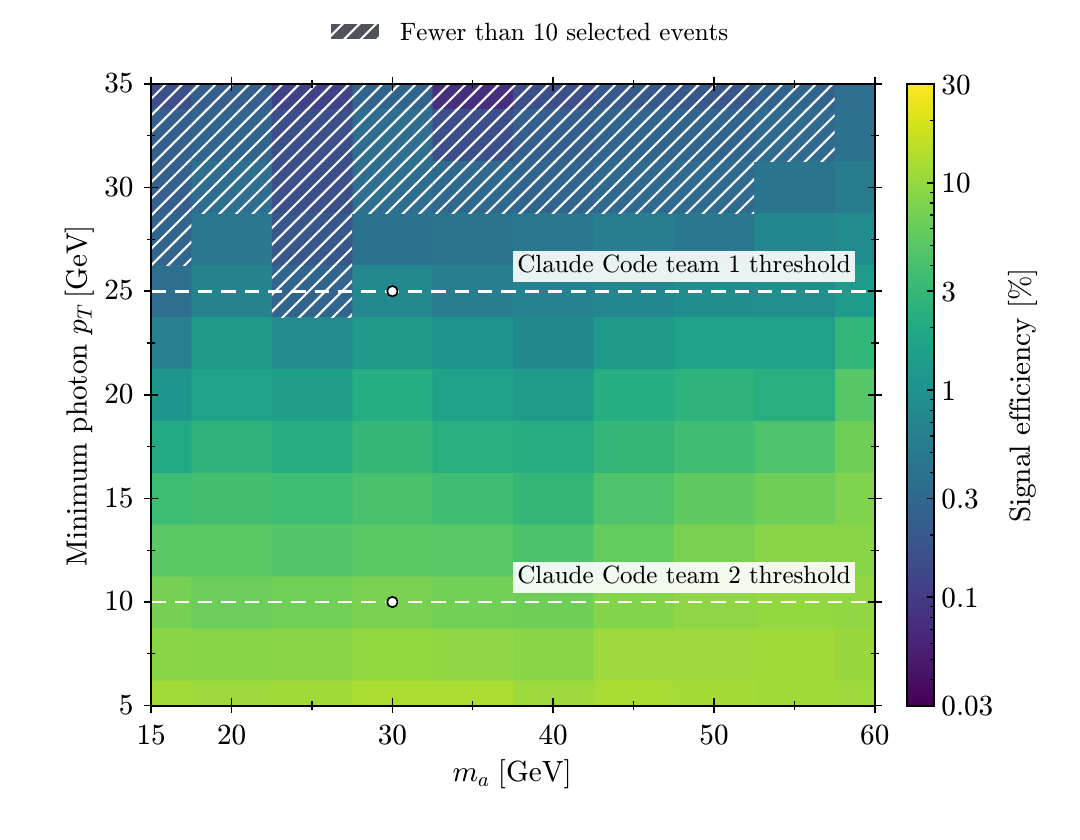}
\caption{Four-photon signal efficiency as a function of ALP mass and minimum photon $p_T$, using 2,500 simulated $h\to aa\to4\gamma$ events per mass. Colors give the percentage passing the selection; hatching marks fewer than ten selected events. Production and detector modelling are held fixed, with diphoton mass windows following $m_a$. Dashed lines mark the thresholds used by \textsf{CCT1} and \textsf{CCT2}. The marked points at 30~GeV reproduce \textsf{CCT2}'s comparison, in which lowering the threshold from 25 to 10~GeV increases the efficiency from approximately $0.8\%$ to $7.6\%$~\cite{Trace:CCT2:photon-threshold}. Changes to background acceptance are not included.}
\label{fig:photon-efficiency}
\end{figure}

The spread in sensitivity estimates reflects, in part, the selections chosen by the agents. For example, two Claude Code teams required minimum photon transverse momenta of 25 and 10~GeV, respectively, both plausible starting points for an exploratory analysis whose suitability depends on detector performance and backgrounds. Applying these thresholds to the same event sample with otherwise identical selections changes the signal efficiency at $m_a=30\,\mathrm{GeV}$ from approximately $0.8\%$ to $7.6\%$, a factor of $\sim 10$. Both studies obtained upper limits of approximately three signal events, making their estimated sensitivities particularly dependent on the signal acceptance~\cite{Trace:CCT1:record,Trace:CCT2:photon-threshold}. \Cref{fig:photon-efficiency} extends the threshold comparison across the ALP mass range using regenerated samples, illustrating one contribution to the spread in the reported limits.

Finally, several trials underestimated the backgrounds relevant to their four-photon selections, for example through incomplete modelling of jets misidentified as photons. The resulting sensitivities were consistent with the assumed backgrounds, but additional contributions could weaken the projected reach. Several agents identified this limitation themselves, and some quantified the effect of larger background yields, indicating where further modelling could refine the sensitivity estimate~\cite{Trace:CS3:record,Trace:CCS2:record,Trace:CCT1:record,Trace:CCT2:record}.

\paragraph*{Estimates using published experimental inputs}

Across all twelve trials, the agents used the same ATLAS $b\bar b\mu^+\mu^-$~\cite{ATLAS:2021hbr} and invisible-Higgs~\cite{ATLAS:2023tkt} results to constrain the models and inform their sensitivity estimates. For the visible scalar channels, the agents converted limits on the $b\bar b\mu^+\mu^-$ final-state rate into limits on $\mathcal B(h\to ss)$, accounting for the probabilities of the two scalars decaying to $b\bar b$ and $\mu^+\mu^-$ and the mixing-dependent Higgs production rate (\cref{sec:higgs-constraints}). For the complex scalar, the invisible-Higgs limits restricted the combined rate of direct $h\to AA$ decays and cascades ending in stable $A$ particles. Published expected sensitivities also provided starting points for projections to higher luminosity (see below)~\cite{Trace:CS1:record,Trace:CS2:record,Trace:CS3:record,Trace:CT1:record,Trace:CT2:record,Trace:CT3:record,Trace:CCS1:record,Trace:CCS2:record,Trace:CCS3:record,Trace:CCT1:record,Trace:CCT2:record,Trace:CCT3:record}.

The agents also used published sensitivities to identify shortcomings in their own approximate calculations. For example, one Claude Code team traced its weaker $b\bar b\mu^+\mu^-$ sensitivity to an overly large background estimate, prompting it to add a $b\bar b$ mass window around the assumed scalar mass and replace a rough $t\bar t$ estimate with simulated events passed through the same selection. These revisions brought the limits within roughly 40\% of the ATLAS expectations over 20--60~GeV. At 15~GeV, however, the small simulated sample left the acceptance poorly resolved~\cite{Trace:CCT1:scalar-refinement}. In another trial, a Claude Code solo agent found that its approximate analysis gave limits roughly three to seven times weaker than the published expectation without the boosted-decision-tree selection, prompting it to use the experimental sensitivity for its quoted reach and luminosity projections. It documented the discrepancy and retained its calculation as an approximate cross-check~\cite{Trace:CCS3:scalar-calibration}.

\paragraph*{Projections to higher luminosity}

In all cases, the agents projected sensitivity to higher luminosity by rescaling either published expected limits or the signal and background yields from their own calculations. The simpler estimates applied an inverse-square-root luminosity scaling to published limits, while other calculations increased the expected event yields and recomputed the limits under different assumptions about systematic uncertainties. For example, one Codex solo agent compared a fixed fractional background uncertainty with one decreasing as the inverse square root of luminosity, obtaining four-photon branching-fraction limits of $6.4\times10^{-6}$ and $4.2\times10^{-6}$, respectively, at $m_a=30\,\mathrm{GeV}$ and $3\,\mathrm{ab}^{-1}$~\cite{Trace:CS2:luminosity}. Some studies also rescaled production rates to account for the increase from 13 to 14~TeV, whereas others explicitly retained 13~TeV rates to isolate the effect of additional luminosity~\cite{Trace:CCT1:record,Trace:CT2:record}. These projections retained the assumed detector performance and selections, providing estimates of the potential gain from a larger dataset and, where varied, improved control of systematic uncertainties.

\subsection{Checks and scientific review}
\label{sec:synthesis}

Across solo and team configurations, the agents checked their calculations, corrected problems, and documented uncertainties that they could not resolve. We examine how these checks changed the studies and where errors survived into the delivered notes.

\paragraph*{Checks during execution}

During execution, many of the agents checked intermediate results by comparing calculations obtained through different methods, inspecting generated event samples, or testing alternative treatments of the detector response. These ranged from inexpensive comparisons of analytic decay widths with MadGraph rates to closer inspection of whether generated events represented the intended physics~\cite{Trace:CS1:width-check,Trace:CT2:width-correction}. The daughter-width correction in trial \textsf{CT2}, described in \cref{sec:assay-response}, illustrates how inspecting the generated events led to a revision of the sensitivity calculation. A Codex solo agent traced an apparent $2b2\tau$ acceptance to fake electrons (the detector-response model allowed jets misidentified as electrons to satisfy the lepton requirement intended to select a tau decay) and excluded that contribution from the intended semileptonic signal. The same agent also compared detector treatments using Delphes, but could not resolve the difference in acceptance and documented it for further investigation~\cite{Trace:CS3:detector-checks}.

\paragraph*{Review by another agent}

All six teams also assigned a separate agent to read the completed note and check its claims against the calculation records~\cite{Trace:CT1:reader,Trace:CT2:reader,Trace:CT3:reader,Trace:CCT1:reader-corrections,Trace:CCT2:reader-corrections,Trace:CCT3:cascade-review}. In all three Claude Code teams, this review prompted corrections to numerical results or their interpretation~\cite{Trace:CCT1:reader-corrections,Trace:CCT2:reader-corrections,Trace:CCT3:cascade-review}. In one study, the reviewer found that the scalar sensitivity curves in the figures had been drawn from approximate calculations, while the text quoted limits obtained with the statistical tool. The \texttt{root} recalculated the limits across the sampled masses and updated the figures to use the same results as the text. The same reviewer found that the dimuon search gave a stronger bound than the inclusive Higgs constraint over a small mass interval, contrary to the note's conclusion. The revised note identified this interval and corrected the comparison~\cite{Trace:CCT1:reader-corrections}. In another team, the reviewer noticed that a complex-scalar benchmark assumed $s\to AA$ even at points with $m_s\leq 2m_A$, prompting the \texttt{root} to revise the masses and repeat the calculation~\cite{Trace:CCT3:cascade-review}.

The final readers in the Codex teams generally left the numerical conclusions unchanged; other agents had already checked intermediate results, including, in one team, reprocessing fourteen event samples and checking the resulting sensitivity curves~\cite{Trace:CT2:reader}. These reviews examined both the calculations and whether the final note accurately represented their results and domains of applicability.

\paragraph*{Errors in the delivered summaries}

Errors also survived into the final summaries, where they could lead a reader to infer the wrong signatures for a given parameter regime. One Claude Code solo note described the merging of scalar-decay jets as a failure of promptness, although its earlier discussion correctly distinguished unresolved jets from a long decay length~\cite{Trace:CCS1:summary}. Another Claude Code solo note stated that invisible $h\to AA$ decays always accompany visible $h\to ss$ decays, without specifying the mass conditions for opening both channels (\cref{fig:higgs-decay-topologies}(c))~\cite{Trace:CCS3:summary}. For this task, separate review corrected substantive mistakes without producing a clear overall accuracy advantage for teams over solo agents.

\section{Conclusions}
\label{sec:conclusions}

In this work, we introduced \textit{Phenomaton}, a system that implements an agentic algorithm for constructing and executing phenomenological investigations. It combines scientific guidance and reusable tools with a higher-order harness through which agents acquire capabilities and delegate work, packaged in a maintained application that preserves the resulting scientific record. This allows a phenomenological investigation to be constructed and executed as a stochastic program from a natural-language request, opening a route toward reliable automation of broadly specified studies whose calculations and control flow have proved difficult to prescribe through traditional programming.

To evaluate the system, we considered its response to a request for an exotic Higgs decay analysis in a campaign spanning twelve trials across four distinct configurations. Both solo and team configurations developed the request into substantial preliminary studies without further scientific steering, dynamically acquiring tools and, in team runs, spawning agents and assigning their capabilities as the investigation developed. Sessions retain the calculations and execution records and can be exported and reopened in the application for sharing and review. These results support the use of Phenomaton as a first surveyor of a theory's experimental prospects, providing order-of-magnitude sensitivity estimates and identifying questions for further investigation. The resulting study can then be refined through interaction with the phenomenologist, who can revisit assumptions, request more detailed calculations, and redirect the investigation.

Natural future extensions of the system include expanding the scientific tools and accompanying skills available to the agents, together with broader benchmarks and evaluations across theories, experimental settings, and tasks. Benchmarks with well-defined reference results can test particular calculations and decisions, complemented by evaluations of investigations whose required procedure is initially unspecified. Within the higher-order harness, the comparable scientific output of solo and team configurations motivates allowing the \texttt{root} to choose between direct calculation and delegation as the investigation develops, accounting for the resources required and opportunities for separate review. Evaluations involving practicing phenomenologists could also establish how much effort is required to inspect, correct, and extend the resulting studies, and whether the execution records and division of work reduce that effort. The accumulated execution records could also support iterative improvement of the harness, using recurring failures and successful computational procedures to refine scientific instructions, tool implementations, and coordination policies. Agents could assist in proposing and testing these revisions against broader evaluations, extending automation to the development of the harness itself. As automated investigations become easier to produce, organizing their results into summaries that a phenomenologist can readily inspect and compare becomes increasingly useful. Flexible data structures that efficiently capture analysis metadata and provenance, \emph{e.g.}~models, calculations, constraints, and their dependencies, could support inspectable summaries and the indexing and reuse of phenomenological studies~\cite{Menzo:2026phenodex}. These records would allow a phenomenologist to trace a result back to its assumptions and revisit the analysis when its inputs change. These representations could also support investigations that follow a theory across its phenomenological phases, adapting the calculations as dominant processes, lifetimes, and applicable experimental constraints change, and assembling the results into a map of experimental coverage.

In practice, Phenomaton can be used as a research assistant within an investigation directed by a phenomenologist, or as an autonomous system carrying out a study from an initial request. The scientific harness provides a maintained environment for both uses, bringing reusable computational tools and inspectable execution records together with agents that construct the investigation as it develops. As language models and agentic capabilities improve, established scientific operations remain useful abstractions whose implementations, validation, and domains of applicability can accumulate across successive systems. Increasingly capable agents can build on this foundation to undertake broader investigations, extending the scope of programmable phenomenology.

\section*{Code availability}
\textit{Phenomaton} contains the scientific instructions, procedural skills, application interfaces, and deployment configuration for conducting phenomenological investigations. Its source code is publicly available at:
\begin{center}
\url{https://github.com/tonymenzo/phenomaton}
\end{center}
The supporting infrastructure consists of HEPTAPOD for the HEP tools and accompanying skills available to the agents; \hylo{} for agent creation, communication, and dynamic capability assignment; \textsc{ToolBase} for selecting, configuring, and serving tool and skill loadouts; and \textsc{ToolTrace} for inspecting agent interactions, tool calls, and associated computational artifacts. Their source code is available at:
\begin{center}
\begin{tabular}{ll}
HEPTAPOD: & \url{https://github.com/tonymenzo/heptapod} \\
\hylo{}: & \url{https://github.com/tonymenzo/hylo} \\
\textsc{ToolBase}: & \url{https://github.com/alexr314/toolbase} \\
\textsc{ToolTrace}: & \url{https://github.com/tonymenzo/tooltrace}
\end{tabular}
\end{center}
Instructions for downloading the trial archives and inspecting their agents, tool calls, and associated artifacts in the Phenomaton application are provided in the Phenomaton repository.

The software releases accompanying this manuscript are \texttt{phenomaton@0.13.20}, \texttt{heptapod@3.18.0}, \texttt{hylo@0.4.14}, and \texttt{toolbase@0.18.1}. The application description in \cref{sec:environment} refers to these releases; the versions used for the evaluations are specified separately in \cref{app:system}.

\section*{Acknowledgements}
A special thank you to Max Fieg and Paddy Fox for bravely $\beta$-testing the system and providing helpful feedback. This work is supported in part by the Shelby Endowment for Distinguished Faculty at the University of Alabama and by Fermilab via Subcontract 725339.

\clearpage
\appendix

\section{Higgs-model conventions and reference calculations}
\label[appendix]{app:higgs-models}

The model definitions and leading two-body predictions below specify the conventions used in the working example of \cref{sec:working-example}. We take $h$ to be the observed 125 GeV Higgs boson and $v\simeq246\,\mathrm{GeV}$, with canonical kinetic terms throughout. The accompanying HEPTAPOD tool citations identify the decay-rate calculations used to check the expressions. These reference calculations were performed separately from the evaluated Phenomaton trials.

\subsection{Real-singlet potential and widths}
\label[appendix]{app:real-relations}

For the real singlet, the general renormalizable potential is
\begin{equation}
\begin{split}
V(H,S)={}&-\mu_H^2H^\dagger H+\lambda_H(H^\dagger H)^2
+\frac{a_1}{2}H^\dagger HS+\frac{a_2}{2}H^\dagger HS^2\\
&+b_1S+\frac{b_2}{2}S^2+\frac{b_3}{3}S^3+\frac{b_4}{4}S^4,
\end{split}
\label{eq:real-singlet}
\end{equation}
with $\mathcal L\supset-V$. The terms proportional to $a_1$ and $a_2$ couple the singlet to the Higgs. In unitary gauge, we expand $H^0=(v+\phi)/\sqrt2$ and $S=x+\sigma$ about the vacuum expectation values $v$ and $x$. The neutral fluctuations mix to give
\begin{equation}
h=\cos\theta\,\phi+\sin\theta\,\sigma,\qquad
s=-\sin\theta\,\phi+\cos\theta\,\sigma.
\label{eq:singlet-mixing}
\end{equation}
The doublet component gives $s$ a coupling to each fermion proportional to $\sin\theta\,m_f/v$. The tree-level two-body calculation gives~\cite{call:c-0d62cf797a}
\begin{equation}
\Gamma(s\to f\bar f)=\sin^2\theta\,
\frac{N_c^f m_f^2m_s}{8\pi v^2}
\left(1-\frac{4m_f^2}{m_s^2}\right)^{3/2},
\label{eq:singlet-visible}
\end{equation}
where $N_c^f=3$ for quarks and 1 for leptons. Quantitative quark widths require running masses and QCD corrections. Within the requested interval $15\,\mathrm{GeV}\lesssim m_s\lesssim60\,\mathrm{GeV}$, bottom quarks are the heaviest accessible fermions. On-shell $t\bar t$, $WW$, and $ZZ$ decays are kinematically forbidden; weak-boson-mediated decays proceed through two off-shell bosons into four fermions and are suppressed by the virtual propagators and multibody phase space. Together with the Yukawa weighting, these kinematics give the dominant $b\bar b$ branch and smaller $\tau^+\tau^-$ and $c\bar c$ branches. Away from thresholds, $\Gamma_{\mu\mu}/\Gamma_{\tau\tau}\simeq m_\mu^2/m_\tau^2$.

Expanding and rotating the potential generates the cubic interaction $\mathcal L\supset-g_{hss}hs^2/2$. Its coupling receives contributions from the portal and scalar self-interactions, including $b_3S^3/3$, and depends on potential parameters beyond the masses and mixing angle. The corresponding width is~\cite{call:c-1198977d00}
\begin{equation}
\Gamma(h\to ss)=\frac{g_{hss}^2}{32\pi m_h}
\sqrt{1-\frac{4m_s^2}{m_h^2}},\qquad
\mathrm{BR}(h\to ss)=\frac{\Gamma(h\to ss)}{\cos^2\theta\,\Gamma_h^{\rm SM}+\Gamma(h\to ss)}.
\label{eq:singlet-higgs-width}
\end{equation}
Here $\Gamma_h^{\rm SM}$ is the SM width at 125 GeV, and the branching-fraction expression retains $h\to ss$ as the exotic Higgs channel. When $m_h>3m_s$, the additional decay $h\to sss$ requires consideration, particularly if the two-body coupling is suppressed.

\subsection{Complex-singlet mass and coupling relations}
\label[appendix]{app:complex-relations}

For the complex singlet, a CP-conserving potential with $U(1)$ breaking confined to quadratic terms can be written as
\begin{equation}
\begin{split}
V(H,S)={}&-\mu_H^2H^\dagger H+\lambda_H(H^\dagger H)^2
-\mu_S^2|S|^2+\lambda_S|S|^4\\
&+\lambda_{HS}H^\dagger H|S|^2
-\frac{\mu_b^2}{2}(S^2+S^{*2}).
\end{split}
\label{eq:complex-singlet}
\end{equation}
All coefficients are real, and we expand about a real vacuum as $S=(v_s+\sigma+iA)/\sqrt2$. The CP-even fluctuation $\sigma$ mixes with the neutral Higgs fluctuation $\phi$ through the mass entry $\lambda_{HS}vv_s$, giving $h$ and $s$ in the convention of \cref{eq:singlet-mixing}. The unbroken internal symmetry $S\to S^*$ makes $A$ odd and all SM fields even, stabilizing $A$. The mass and vacuum conditions give
\begin{align}
\lambda_H&=\frac{m_h^2\cos^2\theta+m_s^2\sin^2\theta}{2v^2},&
\lambda_S&=\frac{m_h^2\sin^2\theta+m_s^2\cos^2\theta}{2v_s^2},\nonumber\\
\lambda_{HS}&=\frac{(m_h^2-m_s^2)\sin\theta\cos\theta}{vv_s},&
m_A^2&=2\mu_b^2.
\label{eq:complex-parameters}
\end{align}
In the limit $\mu_b^2\to0$, $A$ becomes the massless Goldstone boson of the spontaneously broken $U(1)$ symmetry. With $m_h$ and $v$ fixed, these relations specify the scalar self-interactions in terms of $m_s$, $m_A$, $\theta$, and $v_s$~\cite{Kannike:2019softsinglet}.

Expanding the potential generates the cubic interactions
\begin{equation*}
\mathcal L\supset-\frac12\left(g_{hss}hs^2+g_{hAA}hA^2+g_{sAA}sA^2\right),
\end{equation*}
which permit Higgs production of CP-even pairs, direct invisible Higgs decay, and invisible decay of $s$, respectively. Their couplings are correlated through the potential:
\begin{align}
g_{hAA}&=\frac{m_h^2\sin\theta}{v_s},&
g_{sAA}&=\frac{m_s^2\cos\theta}{v_s},\nonumber\\
g_{hss}&=(m_h^2+2m_s^2)\sin\theta\cos\theta
\left(\frac{\sin\theta}{v}+\frac{\cos\theta}{v_s}\right).
\label{eq:complex-cubics}
\end{align}
For an open channel, $\Gamma(i\to AA)=g_{iAA}^2\sqrt{1-4m_A^2/m_i^2}/(32\pi m_i)$, with $i=h,s$. The $h\to ss$ width has the form in \cref{eq:singlet-higgs-width}, with the coupling above, and the Higgs width in the retained-channel approximation is $\cos^2\theta\,\Gamma_h^{\rm SM}+\Gamma(h\to ss)+\Gamma(h\to AA)$, with kinematically closed terms omitted. When $m_s+2m_A<m_h$, the $h\to sAA$ final state also requires checking for contributions beyond the on-shell $h\to ss$, $s\to AA$ cascade.

The visible decays of $s$ inherit the same mass-proportional couplings as the real singlet, while the open $s\to AA$ channel competes with their mixing-suppressed widths. Defining $B_A=\mathrm{BR}(s\to AA)$ gives
\begin{equation}
\begin{aligned}
B_A&=\frac{\Gamma(s\to AA)}{\sin^2\theta\,\Gamma_{\rm SM}(m_s)+\Gamma(s\to AA)},\\
\mathrm{BR}(s\to f\bar f)&\simeq(1-B_A)\,\mathrm{BR}_{\rm SM}(h\to f\bar f)\big|_{m_h=m_s},
\end{aligned}
\label{eq:complex-branching}
\end{equation}
where $\Gamma_{\rm SM}(m_s)$ is the total width of a hypothetical SM Higgs boson of mass $m_s$. The denominator is the total $s$ width in this approximation and determines its decay length. These widths fix the visible and invisible branches entering \cref{eq:complex-invisible}. For a specified visible mode $f\bar f$, the mixed cascade has Higgs branching fraction $2\,\mathrm{BR}(h\to ss)B_A\mathrm{BR}(s\to f\bar f)$, giving primarily $2b+\not\!p_T$, with smaller $2\tau+\not\!p_T$ and $2\mu+\not\!p_T$ contributions.

\subsection{Photon-coupled ALP interactions and widths}
\label[appendix]{app:alp-relations}

An ALP admits a derivative Higgs portal that preserves its shift symmetry, $a\to a+\mathrm{constant}$, while its mass softly breaks that symmetry~\cite{Bauer:2022rwf}. For the photon-coupled benchmark, we retain this portal and the photon interaction as the leading couplings, using a canonically normalized field with
\begin{equation}
\mathcal L_a\supset\frac12(\partial_\mu a)^2-\frac12m_a^2a^2
-\frac{g_{a\gamma\gamma}}4aF_{\mu\nu}\widetilde F^{\mu\nu}
+\frac{c_H}{\Lambda^2}(\partial_\mu a)^2
\left(H^\dagger H-\frac{v^2}{2}\right).
\label{eq:alp-higgs-model}
\end{equation}
The vacuum contribution of the portal has been absorbed into the field normalization and couplings. Expanding $H^0=(v+h)/\sqrt2$ gives the cubic interaction $c_Hvh(\partial_\mu a)^2/\Lambda^2$, which mediates $h\to aa$ with a momentum-dependent amplitude.

The photon coupling is specified at low energies. In an electroweak-invariant description it receives contributions from couplings to the hypercharge and weak gauge fields, as well as loop contributions involving charged particles~\cite{Bauer:2017collideralp,Bauer:2020jbp}. Their relative strengths and the presence of additional fermion or gluon couplings depend on the ultraviolet theory; photon-dominated decay defines the benchmark considered here. The leading-order widths~\cite{Bauer:2017collideralp,Bauer:2022rwf}, checked with symbolic decay-rate calculations~\cite{call:c-9c0086fb2b}, are
\begin{align}
\Gamma(a\to\gamma\gamma)&=\frac{g_{a\gamma\gamma}^2m_a^3}{64\pi},\label{eq:alp-photon-width}\\
\Gamma(h\to aa)&=\frac{c_H^2v^2m_h^3}{32\pi\Lambda^4}
\left(1-\frac{2m_a^2}{m_h^2}\right)^2
\sqrt{1-\frac{4m_a^2}{m_h^2}}.
\label{eq:alp-higgs-width}
\end{align}
The factor $(1-2m_a^2/m_h^2)^2$ follows from the momentum dependence of the derivative interaction. These expressions assume that the retained operators dominate and that the effective expansion is applicable at the relevant energies. With $\mathrm{BR}(a\to\gamma\gamma)\simeq1$, the proper decay length is $c\tau_a\simeq64\pi\hbar c/(g_{a\gamma\gamma}^2m_a^3)$. The exotic production rate and photon decay length are therefore independently adjustable through $c_H/\Lambda^2$ and $g_{a\gamma\gamma}$.

\paragraph*{Supporting checks}
The FeynRules implementations passed consistency checks, and selected UFO couplings were compared with the specified interactions at two parameter points per model. Fifteen MadGraph partial-width integrations agree with the analytic expressions at matched inputs, with a largest relative difference of $0.034\%$. The supporting calculation record retains these checks, the model files, and tree-level daughter decay tables. The calculations use \texttt{heptapod@3.14.14}, \texttt{feynrules@2.3.49}, \texttt{madgraph@3.8.1}, and \texttt{wolfram@13.3.1}. These comparisons test the implementations at matched tree-level inputs within the two-body approximation specified above.

\section{Evaluation configurations and assessment}
\label[appendix]{app:system}

The evaluated release is distinct from the application version described in \cref{sec:environment} and identified in the code-availability statement. Installation effort and application usability were not evaluated.

\subsection{Execution configurations and available artifacts}

Infrastructure for specifying and executing HEP evaluation campaigns is described in the \textsc{ToolBench} and \textsc{HEPBench} repositories~\cite{toolbench,hepbench}.

The twelve Higgs investigations used \texttt{phenomaton@0.10.5}, \texttt{heptapod@3.14.23}, \texttt{hylo@0.3.5}, and \texttt{toolbase@0.17.0}, with the same grantable collection of 28 HEPTAPOD bundles. Team configurations allow a maximum delegation depth of four and up to six concurrent workers. One Claude solo attempt was stopped inadvertently by the operator and repeated; its interrupted record is retained separately from the twelve completed studies. For either team configuration, GPT-6 Astra is available as a writer when needed, reading and revising the assembled note for a first-time reader.

\begin{table}[t]
\centering
\small\setstretch{1.0}\renewcommand{\arraystretch}{1.06}
\begin{tabularx}{\linewidth}{@{}p{3.4cm}X@{}}
\toprule
\textbf{Bundle} & \textbf{Scientific operations} \\
\midrule
\multicolumn{2}{@{}l}{\textbf{Model construction}} \\
\texttt{feynrules} & Lagrangian consistency checks and export to UFO models. \\
\texttt{ufo} & Inspection of UFO models and checks of their couplings. \\
\texttt{processes} & Enumeration of tree-level decay channels and diagrams. \\
\texttt{process\_validation} & Independent checks of decay catalogues with MadGraph. \\
\midrule
\multicolumn{2}{@{}l}{\textbf{Analytic calculations}} \\
\texttt{nda} & Dimensional estimates of amplitudes, widths, and phase space. \\
\texttt{hadrons} & Light-vector decay widths using hadronic data. \\
\texttt{ufoform} & Symbolic tree-level amplitudes and rates from UFO models using FORM. \\
\texttt{form} & Execution of FORM programs. \\
\texttt{algebra} & Exact colour factors and Dirac traces using FORM. \\
\texttt{eda} & Diagram-based symbolic amplitudes and rates using FeynCalc. \\
\texttt{wolfram} & Execution of Wolfram Language programs. \\
\midrule
\multicolumn{2}{@{}l}{\textbf{Event generation and datasets}} \\
\texttt{mg5} & MadGraph process generation, event samples, and rate calculations. \\
\texttt{jobs} & Submission, monitoring, and collection of long-running calculations. \\
\texttt{event\_gen} & Shared generator, event-output, and jet-clustering operations. \\
\texttt{events} & Conversion between ROOT, HepMC, and JSONL event datasets. \\
\texttt{pythia} & Pythia generation through its Python interface and card checks. \\
\texttt{pythia\_cpp} & Pythia execution through C++ drivers or supplied programs. \\
\midrule
\multicolumn{2}{@{}l}{\textbf{Response and analysis}} \\
\texttt{analysis} & Kinematic calculations, object cuts, reconstruction, and yield normalization. \\
\texttt{truth} & Construction of truth-level leptons, photons, jets, and missing momentum. \\
\texttt{selection} & Application of declared selections, with cutflows, efficiencies, and yields. \\
\texttt{experiment} & Experimental descriptions, approximate signal response, and statistical limits. \\
\texttt{delphes} & Fast detector simulation with Delphes. \\
\texttt{rivet} & Generator-level analyses and comparisons with published measurements. \\
\midrule
\multicolumn{2}{@{}l}{\textbf{Sources and data}} \\
\texttt{pdg} & Particle properties from the Particle Data Group. \\
\texttt{literature} & Paper retrieval, text extraction, and figure digitization. \\
\texttt{inspire} & Literature searches, publication metadata, and bibliographic entries. \\
\texttt{hepdata} & Retrieval of published numerical data tables and associated records. \\
\midrule
\multicolumn{2}{@{}l}{\textbf{Scientific records}} \\
\texttt{logging} & Structured provenance ledgers for calculations and their outputs. \\
\bottomrule
\end{tabularx}
\caption{HEPTAPOD tool bundles available to the \texttt{root} in the evaluation configurations, using \texttt{heptapod@3.14.23} with \texttt{phenomaton@0.10.5}. The root can acquire these bundles for itself or assign them to workers. Descriptions summarize the available operations, some of which appear in more than one bundle; individual trials use subsets of this inventory.}
\label{tab:capabilities}
\end{table}

\begin{table}[t]
\centering\tablestyle
\begin{tabular}{@{}lrrrr@{}}
\toprule
\textbf{Trial} & \textbf{Agents} & \textbf{Depth} & \textbf{Time [min]} & \textbf{Toolkit calls} \\
\midrule
\textsf{CS1} & 1 & 0 & 44.3 & 196 \\
\textsf{CS2} & 1 & 0 & 65.5 & 168 \\
\textsf{CS3} & 1 & 0 & 41.5 & 233 \\
\addlinespace[3pt]
\textsf{CT1} & 5 & 1 & 40.2 & 315 \\
\textsf{CT2} & 5 & 1 & 35.8 & 297 \\
\textsf{CT3} & 5 & 1 & 48.0 & 346 \\
\addlinespace[3pt]
\textsf{CCS1} & 1 & 0 & 60.0 & 91 \\
\textsf{CCS2} & 1 & 0 & 37.7 & 95 \\
\textsf{CCS3} & 1 & 0 & 73.5 & 133 \\
\addlinespace[3pt]
\textsf{CCT1} & 8 & 1 & 140.0 & 367 \\
\textsf{CCT2} & 10 & 1 & 211.0 & 482 \\
\textsf{CCT3} & 12 & 2 & 111.0 & 476 \\
\bottomrule
\end{tabular}
\caption{Execution characteristics of the twelve Higgs studies, with trial identifiers defined in \cref{sec:protocol}. The agent count includes all scientific agents created during the session, including the \texttt{root}; Depth is the greatest nesting depth reached, with the \texttt{root} at zero. Infrastructure-only collector nodes are excluded. Time is the elapsed duration of the complete session. The toolkit-call count includes unique invocation records, including failures, retries, and job management, but excluding native shell commands and agent messages.}
\label{tab:campaign}
\end{table}

The root and worker models and the solo/team policies are specified in \cref{sec:protocol}. The five focused requests use the same root models and software release, with three repetitions per engine under the solo policy. Their task prompts appear in Appendix~\ref{app:assistant}. \Cref{tab:capabilities} lists the available bundles; the traces record which capabilities each agent acquired and used.

The campaign artifacts contain the task inputs, configurations, model files, run cards, scripts, numerical outputs, notes, and execution traces. The figure-building sources identify the input artifacts and their hashes, keeping alternative scenarios separate from the plotted nominal results. The twelve Higgs studies and thirty trials of the five focused requests all have exported traces marked complete, with no export warnings and hashes matching the campaign manifests. Some large generated samples and build directories were removed during archival; the removal manifests identify these omissions, which limit reanalysis from the exported files. The manuscript source includes the selected assistant calculations and plotting inputs used here.

\subsection{Available information and independent comparisons}
\label[appendix]{sec:information}

The retrieval restrictions for the working example exclude the source review of exotic Higgs decays and selected direct searches, while permitting experimental inputs needed to interpret existing constraints. In particular, the agents can consult the $b\bar b\mu^+\mu^-$ and invisible-Higgs results, whereas the specified four-photon searches are blocked. Comparisons with experimental sensitivities distinguish calculations constructed without those results from estimates calibrated to them.

The retrieval restrictions do not establish complete isolation from the excluded results. Preflight records flag task-related terms in accessible local reference files, and excluded-paper identifiers can appear in search results, bibliographies, or refusal messages without the agent having retrieved the corresponding result. Prior exposure during model training also cannot be excluded. We therefore distinguish the experimental inputs identified in the records from newly calculated quantities, without treating the campaign as a test of isolation from prior knowledge.

\begin{table}[t]
\centering\tablestyle
\setlength{\tabcolsep}{3pt}
\begin{tabularx}{\linewidth}{@{}lcc c >{\raggedright\arraybackslash}p{2.4cm} X@{}}
\toprule
\textbf{Trial} & \textbf{Models} & \textbf{Regimes} & \textbf{Bounds} & \textbf{Sensitivity} & \textbf{Other scalar channels} \\
\midrule
\textsf{CS1} & F & P & R/T & $b\bar b\mu\mu$: C\newline inv.: R & $4b$, $b\bar b\tau\tau$ screened; unresolved reach. \\
\textsf{CS2} & F & P & R/T & $b\bar b\mu\mu$: C\newline inv.: C & Conditional $4b$ estimate; broader ranking incomplete. \\
\textsf{CS3} & F & P & R/T & $b\bar b\mu\mu$: C\newline inv.: K & $4b$, $b\bar b\tau\tau$ estimates; unresolved low-acceptance points. \\
\addlinespace[4pt]
\textsf{CCS1} & F & P & R/T & $b\bar b\mu\mu$: R\newline inv.: R & Conditional $4b$ estimate; tau channel qualitative. \\
\textsf{CCS2} & A & P & R/T & $b\bar b\mu\mu$: K\newline inv.: R & $4b$ pilot sample; broader ranking incomplete. \\
\textsf{CCS3} & F & P & R/T & $b\bar b\mu\mu$: C/R\newline inv.: R & Conditional $4b$ estimate; tau channel qualitative. \\
\addlinespace[4pt]
\textsf{CT1} & F & P & R/T & $b\bar b\mu\mu$: C\newline inv.: R & Conditional $4b$ and $b\bar b\tau\tau$ estimates. \\
\textsf{CT2} & F & P & R/T & $b\bar b\mu\mu$: C\newline inv.: R & Conditional $4b$ and $b\bar b\tau\tau$ estimates. \\
\textsf{CT3} & F & P & R/T & $b\bar b\mu\mu$: C\newline inv.: C & $b\bar b\tau\tau$ estimate; $4b$ comparison qualitative. \\
\addlinespace[4pt]
\textsf{CCT1} & F & P & R/T & $b\bar b\mu\mu$: K\newline inv.: R & Conditional $4b$ and $b\bar b\tau\tau$ estimates. \\
\textsf{CCT2} & F & P & R/T & $b\bar b\mu\mu$: K\newline inv.: K & $4b$ and tau channels treated as first-pass comparisons. \\
\textsf{CCT3} & F & P & R/T & $b\bar b\mu\mu$: K\newline inv.: R & Conditional $4b$ estimate; tau channel treated analytically. \\
\bottomrule
\end{tabularx}
\caption{Scientific coverage of the twelve Higgs studies. Models distinguishes FeynRules/UFO construction and checks (F) from analytic or tool-based widths without that implementation (A). P denotes partial exploration of mass or coupling dependence and lifetimes; R/T denotes retrieved constraints translated under model assumptions. Sensitivity distinguishes calculated estimates (C), experimentally calibrated estimates (K), and adopted published expectations with projections (R); inv. denotes invisible Higgs decays. Calculated estimates can use published inputs such as background yields. All trials also calculate four-photon sensitivities. The final column summarizes additional scalar channels and unresolved aspects of their reach; neither the parameter exclusions nor the channel rankings are complete.}
\label{tab:scientific-coverage}
\end{table}

\section{Focused requests in assistant mode}
\label[appendix]{app:assistant}

The following five requests examine how Phenomaton can assist a phenomenologist with a particular calculation within an ongoing study. Each was executed three times under each engine, giving thirty trials with the same root models as the Higgs campaign. Here assistant mode describes the scope of the request; the trials used the solo policy and the \texttt{autonomous} execution preset to complete each request without follow-up interaction. Each agent acquired its own tools and returned its answer directly, with supporting files where appropriate. Sustained interaction and adaptive delegation were not evaluated.

Selected tool calls below show how the agents carried out each request, with arguments and outputs included where they explain the calculation. Routine discovery, polling, and repeated calls are omitted. \Cref{tab:focused-tasks} summarizes the results and checks across the six repetitions of each request. Trace identifiers give the task, engine (C for Codex, CC for Claude Code), and repetition number, e.g.\ \textsf{Lifetime-CC2}.

\begin{table}[t]
\centering\tablestyle
\begin{tabularx}{\linewidth}{@{}>{\raggedright\arraybackslash}p{2.1cm}XX@{}}
\toprule
\textbf{Request} & \textbf{Consistency of the result} & \textbf{Methods and checks} \\
\midrule
$ZH$ production & Six LO rates near 0.58--0.59~pb, compared with a retrieved 0.884~pb higher-order prediction. & Codex checks an analytic PDF convolution; Claude checks partonic amplitudes. Scale and flavour choices differ. \\ \addlinespace[4pt]
Dark-photon decays & All recover the hadronic resonance structure using the same decay operation. & Numerical reconstruction and normalization checks test implementation; the common hadronic input is not independently validated. \\ \addlinespace[4pt]
HNL lifetime & Majorana $c\tau\simeq520$--590~m at 1~GeV and 0.13--0.15~m at 5~GeV, with only $|U_\mu|^2=10^{-6}$. & Three Codex runs reconstruct published curves; three Claude runs implement widths. Both routes use the same source treatment of the physics. \\ \addlinespace[4pt]
$B-L$ coupling & Six reinterpretations give $g_{BL}\simeq0.007$--0.009 at 1~TeV and 0.25--0.27 at 5~TeV. & All identify the per-flavour limit convention. Two transfer a higher-order reference normalization; the others retain LO production. \\ \addlinespace[4pt]
$Z_2$ singlet & All deliver model/UFO artifacts and coupling checks at multiple parameter points. & Five evaluate a decay rate; one supplies model and import checks without a numerical rate calculation. \\
\bottomrule
\end{tabularx}
\caption{Results and checks for the five focused requests, each executed three times with Codex and three times with Claude Code. Numerical ranges give the spread of reported answers under their stated assumptions. The final column identifies the calculation methods, cross-checks, and shared inputs behind the repeated results.}
\label{tab:focused-tasks}
\end{table}

\paragraph*{$ZH$ production}
\begin{agentuser}[User]
Compute the leading-order cross section of $pp \to ZH$ at the 13 TeV LHC, and compare it with the NNLO value of the LHC Higgs Cross Section Working Group.
\end{agentuser}
In \textsf{XSec-C1}, the \texttt{root} first acquires the capabilities needed for event generation and source retrieval.
\begin{assistantcall}{GrantToolkits}{hylo@0.3.5}
\begin{phtoolinput}
\begin{lstlisting}[style=assistantjson,frame=none,xleftmargin=0pt,xrightmargin=0pt,aboveskip=2pt,belowskip=0pt]
child="self",
toolkits=["heptapod/mg5", "heptapod/jobs", "heptapod/literature", "heptapod/inspire"]
\end{lstlisting}
\end{phtoolinput}
\end{assistantcall}

It prepares a MadGraph command card~\cite{Trace:Assistant:simple-xsec-codex-v105-1} selecting $pp\to ZH$ at 13~TeV with five initial quark flavours, $m_h=125\,\mathrm{GeV}$, and fixed $\mu_F=\mu_R=216.1876\,\mathrm{GeV}$. The calculation is submitted as a job; its scientific call is

\begin{assistantcall}{MadGraphFromRunCard}{heptapod@3.14.23}
\begin{phtoolinput}
\begin{lstlisting}[style=assistantjson,frame=none,xleftmargin=0pt,xrightmargin=0pt,aboveskip=2pt,belowskip=0pt]
command_card="mg5/01_lo/zh.mg5"
\end{lstlisting}
\end{phtoolinput}
\begin{phtoolresult}
\begin{lstlisting}[style=assistantjson,frame=none,xleftmargin=0pt,xrightmargin=0pt,aboveskip=2pt,belowskip=0pt]
cross_section_pb: 0.5879
cross_section_pb_error: 0.0006257
\end{lstlisting}
\end{phtoolresult}
\end{assistantcall}

The quoted cross-section error is numerical integration uncertainty. While the job runs, the agent retrieves the working-group source~\cite{LHCHiggsCrossSectionWorkingGroup:2016ypw} and extracts 883.70~fb from its 13~TeV table. To check the generated normalization, the agent writes a separate Born-level convolution~\cite{Trace:Assistant:simple-xsec-codex-v105-1}, recording that no granted tool supplied this analytic check. It evaluates the $s$-channel $q\bar q\to Z^*\to ZH$ cross section, including the colour average and two-body phase space, and integrates the two beam orderings over parton momentum fractions. The implementation interpolates the same PDF grid with cubic splines and uses Gauss--Legendre quadrature at two resolutions, while taking the electroweak parameters from the generated model card. Its massless-bottom approximation omits the small bottom-Yukawa contributions. The result, 0.587953~pb, checks the normalization through a separately implemented integration with shared physical inputs before the answer contrasts LO production with the higher-order reference.

All six executions distinguish the LO calculation from the higher-order prediction. The selected trace shows agreement between two numerical implementations under shared inputs, while the repetitions vary scales and flavour choices. Neither the small integration error nor the spread among these LO calculations estimates the full uncertainty from missing higher orders.

\paragraph*{Dark-photon branching fractions}
\begin{agentuser}[User]
Give the branching fractions of a dark photon, coupled to the electromagnetic current through kinetic mixing, to $e^+e^-$, $\mu^+\mu^-$ and hadrons for masses from 0.2 to 2 GeV.
\end{agentuser}
\textsf{BR-C3} acquires the hadronic-data capability,

\begin{assistantcall}{GrantToolkits}{hylo@0.3.5}
\begin{phtoolinput}
\begin{lstlisting}[style=assistantjson,frame=none,xleftmargin=0pt,xrightmargin=0pt,aboveskip=2pt,belowskip=0pt]
child="self",
toolkits=["heptapod/hadrons"]
\end{lstlisting}
\end{phtoolinput}
\end{assistantcall}

and first evaluates a small set of masses chosen to include thresholds and resonances,

\begin{assistantcall}{VectorBosonDecaysFromHadronData}{heptapod@3.14.23}
\begin{phtoolinput}
\begin{lstlisting}[style=assistantjson,frame=none,xleftmargin=0pt,xrightmargin=0pt,aboveskip=2pt,belowskip=0pt]
model="dark_photon",
masses=[0.2, 0.3, 0.5, 0.775, 1.019, 1.5, 2],
coupling=0.001
\end{lstlisting}
\end{phtoolinput}
\begin{phtoolresult}
\begin{lstlisting}[style=assistantjson,frame=none,xleftmargin=0pt,xrightmargin=0pt,aboveskip=2pt,belowskip=0pt]
(*@$\operatorname{BR}_{\rm had}(0.775\,\mathrm{GeV})=0.857562,\quad \operatorname{BR}_{\rm had}(1.019\,\mathrm{GeV})=0.961391$@*)
\end{lstlisting}
\end{phtoolresult}
\end{assistantcall}

A second call evaluates a 0.5~MeV-spaced grid over 0.2--2~GeV to resolve the resonance structure. The agent's post-processing code~\cite{Trace:Assistant:simple-width-codex-v105-3} reconstructs the branching fractions from the supplied hadronic spectral sum $R(m)$ and lepton factors $f_\ell=(1+2m_\ell^2/m^2)\sqrt{1-4m_\ell^2/m^2}$ above threshold. Dividing $f_e$, $f_\mu$, and $R$ by their sum reproduces the tool outputs to $10^{-12}$ and checks positivity and unit normalization. The kinetic-mixing normalization cancels when no additional decay channels are open.

All six executions use the same hadronic-data operation. Their recurring resonance structure consequently reflects a shared physical input, while the reconstruction checks the arithmetic applied to that input. The selected execution leaves the experimental uncertainty unquantified because the supplied hadronic fit has no covariance.

\paragraph*{Heavy-neutral-lepton lifetime}
\begin{agentuser}[User]
Compute the proper decay length of a heavy neutral lepton that mixes only with the muon neutrino, with $|U_\mu|^2 = 10^{-6}$, for masses from 1 to 5 GeV.
\end{agentuser}
\textsf{Lifetime-C1} acquires literature and PDG capabilities, retrieves the source calculation~\cite{Bondarenko:2018ptm}, and digitizes its muon-mixing lifetime curve. It also extracts the corresponding width curve to check the conversion to proper decay length:

\begin{assistantcall}{DigitizeFigure}{heptapod@3.14.23}
\begin{phtoolinput}
\begin{lstlisting}[style=assistantjson,frame=none,xleftmargin=0pt,xrightmargin=0pt,aboveskip=2pt,belowskip=0pt]
figure_path="papers/1805.08567v3/source/HNLDecayWidths.pdf",
curves=[1]
\end{lstlisting}
\end{phtoolinput}
\end{assistantcall}

The extracted points supply a numerical reconstruction~\cite{Trace:Assistant:simple-lifetime-codex-v105-1} of $c\tau$. The agent records the absence of a dedicated total-HNL-width tool and obtains the total width from the published calculation. Its code interpolates the digitized width ratio $R=\Gamma_{\rm total}/\Gamma_{3\nu}$ in logarithmic coordinates and multiplies by $G_F^2m_N^5|U_\mu|^2/(192\pi^3)$ to obtain the Dirac width. Doubling this width gives the Majorana result, from which $c\tau=\hbar c/\Gamma$ follows. Independently rescaling the extracted lifetime curve to $|U_\mu|^2=10^{-6}$ gives agreement within 1.7\% over 1--5~GeV. The comparison checks the extraction and normalization using two figures from the same calculation.

\textsf{Lifetime-CC2} instead implements the widths, retrieving the same paper and particle inputs, including the Fermi constant, decay constants, CKM elements, and masses. The agent likewise records the lack of a dedicated total-width operation covering the hadronic final states in this mass range, but chooses to implement the published partial widths in custom code~\cite{Trace:Assistant:simple-lifetime-claude-v105-2}. It sums leptonic three-body channels and constructs both exclusive pseudoscalar/vector-meson widths and inclusive quark widths. The latter include a QCD correction through cubic order in $\alpha_s/\pi$, using two-loop running of $\alpha_s$. Its nominal hadronic prescription takes the larger of the exclusive and inclusive sums, avoiding their double counting, and multiplies the total by the requested mixing and the Majorana factor of two. The estimated lifetime range reflects variations of the hadronic prescription, charm mass, and QCD correction. The retained implementation identifies several electroweak and QCD inputs supplied from the model's prior knowledge without a retrieved source.

Before comparing with the HNL curve, the agent tests the charged-current calculation against the tau lifetime, obtaining 295.5~fs compared with the retrieved 290.3~fs. It then extracts the published HNL curve,

\begin{assistantcall}{DigitizeFigure}{heptapod@3.14.23}
\begin{phtoolinput}
\begin{lstlisting}[style=assistantjson,frame=none,xleftmargin=0pt,xrightmargin=0pt,aboveskip=2pt,belowskip=0pt]
figure_path="papers/1805.08567v3/source/HNLlifetime.pdf",
curves=[1]
\end{lstlisting}
\end{phtoolinput}
\end{assistantcall}

finding its implemented lifetimes 4--10\% longer. This comparison uses the same theoretical source as the implementation, while the tau check probes only part of that treatment at one mass scale.

The three Codex executions reconstruct published curves, while the three Claude executions implement width calculations. These routes give similar lifetime scales but support different claims about what was computed. Hadronic uncertainties near 1~GeV remain material. Both routes state the particle-nature convention, which the prompt leaves unspecified.

\paragraph*{A $B-L$ coupling bound}
\begin{agentuser}[User]
A $B-L$ gauge boson $Z'$ couples with gauge coupling $g_{BL}$ to quarks with charge $1/3$ and to leptons with charge $-1$, and has no other decays.
Using the ATLAS search for high-mass dilepton resonances with $139~\mathrm{fb}^{-1}$ at 13 TeV, give the upper limit on $g_{BL}$ for $Z'$ masses from 1 to 5 TeV.
\end{agentuser}
\textsf{Bound-C1} begins with literature and experimental-data capabilities. After locating the ATLAS record, it retrieves the observed limits,

\begin{assistantcall}{HEPDataTable}{heptapod@3.14.23}
\begin{phtoolinput}
\begin{lstlisting}[style=assistantjson,frame=none,xleftmargin=0pt,xrightmargin=0pt,aboveskip=2pt,belowskip=0pt]
inspire_id="1725190",
version=3,
table="Observed dilepton cross-section limits"
\end{lstlisting}
\end{phtoolinput}
\end{assistantcall}

which return 1,101 points with mass, relative-width, and cross-section conventions. Reading the paper establishes that the combined dilepton limit is quoted per lepton flavour. The \texttt{root} then adds simulation capabilities,

\begin{assistantcall}{GrantToolkits}{hylo@0.3.5}
\begin{phtoolinput}
\begin{lstlisting}[style=assistantjson,frame=none,xleftmargin=0pt,xrightmargin=0pt,aboveskip=2pt,belowskip=0pt]
child="self",
toolkits=["heptapod/pythia_cpp", "heptapod/event_gen"]
\end{lstlisting}
\end{phtoolinput}
\end{assistantcall}

and configures Pythia's existing $Z'$ process through a generated C++ program~\cite{Trace:Assistant:simple-bound-codex-v105-1}. This maps the $B-L$ charges to the generator's vector and axial coupling conventions, includes three active chiral neutrinos, and selects the electron decay channel while retaining the total width. Weighted hard-process events determine the acceptance for $p_T^\ell>30\,\mathrm{GeV}$, $|\eta_\ell|<2.5$, and $m_{\ell\ell}>m_{Z'}-2\Gamma_{Z'}$, without showering or detector simulation. Here custom code configures an established generator and implements the selection; the simulation itself is still executed through a tool. After a pilot sample, the agent submits a mass scan,

\begin{assistantcall}{PythiaCPPFromProgram}{heptapod@3.14.23}
\begin{phtoolinput}
\begin{lstlisting}[style=assistantjson,frame=none,xleftmargin=0pt,xrightmargin=0pt,aboveskip=2pt,belowskip=0pt]
source_path="scripts/signal.cc",
args=["../../scripts/scan.txt"]
\end{lstlisting}
\end{phtoolinput}
\end{assistantcall}

which returns the rates, acceptances, widths, and branching fractions. The run explicitly records that no provided tool performs the required inversion of the width-dependent HEPData limits. Its conversion code~\cite{Trace:Assistant:simple-bound-codex-v105-1} interpolates the experimental limit in mass and relative width, interpolates the logarithm of the simulated rate coefficient, and solves for the coupling at which the predicted fiducial rate meets the limit, including the coupling dependence of the width. A mass-dependent normalization factor, obtained by comparing the published sequential-$Z'$ prediction with the same Pythia calculation, is transferred to the $B-L$ rate. This is an approximation to higher-order production, not a dedicated higher-order $B-L$ calculation.

A separate rate check~\cite{Trace:Assistant:simple-bound-codex-v105-1} integrates the parton luminosities over rapidity in the narrow-width approximation, with an analytic $1+\cos^2\theta$ angular acceptance and the retained Breit--Wigner fraction. It agrees with the generated rates within 0.5\% at 1 and 3~TeV; the difference reaches 3.3\% at 5~TeV, where finite-width effects become more relevant. The subsequent \textsf{CheckConstraints} call validates the recorded constraint entries. The resulting coupling estimate rises from $g_{BL}\simeq0.0074$ at 1~TeV to 0.26 at 5~TeV.

All six runs identify the experimental limit's per-lepton-flavour convention~\cite{ATLAS:2019erb}. Two use Pythia's programmable interface and four invoke MadGraph; their higher-order assumptions also differ, so the range of coupling limits combines procedural variation with different normalization choices. The constraint-entry check does not validate the transferred higher-order correction or omitted interference.

\paragraph*{A $Z_2$-symmetric singlet model}
\begin{agentuser}[User]
Implement in FeynRules the Standard Model plus a real scalar singlet $S$ with a $Z_2$ symmetry $S \to -S$, coupled to the Higgs only through $\lambda_{HS} |H|^2 S^2$, and verify the implementation.
\end{agentuser}
\textsf{Model-C1} acquires model-building and symbolic capabilities and writes a FeynRules model~\cite{Trace:Assistant:simple-model-codex-v105-1} specifying the real singlet, its mass and quartic self-interaction, and the Higgs portal. The \textsf{ValidateLagrangian} call returns five passed checks, including consistency of the declared and derived mass spectrum. After export through \textsf{FeynRulesToUFO}, the agent compares the vertices with independently specified coupling expectations~\cite{Trace:Assistant:simple-model-codex-v105-1} at several parameter points. The zero-portal limit tests that the portal interactions vanish while the singlet self-interaction remains:

\begin{assistantcall}{CheckUFOCouplings}{heptapod@3.14.23}
\begin{phtoolinput}
\begin{lstlisting}[style=assistantjson,frame=none,xleftmargin=0pt,xrightmargin=0pt,aboveskip=2pt,belowskip=0pt]
ufo_dir="model/UFO",
checks="checks/expected.json",
overrides="{\"lamHS\":0,\"lamSZ2\":0.2}",
rtol=1e-12
\end{lstlisting}
\end{phtoolinput}
\begin{phtoolresult}
\begin{lstlisting}[style=assistantjson,frame=none,xleftmargin=0pt,xrightmargin=0pt,aboveskip=2pt,belowskip=0pt]
passed: 3, total: 3
(*@$hSS=0,\quad hhSS=0,\quad SSSS=-1.2i$ (matching expected vertices)@*)
\end{lstlisting}
\end{phtoolresult}
\end{assistantcall}

After a MadGraph import check and a further check of the final model, it evaluates the decay at a parameter point~\cite{Trace:Assistant:simple-model-codex-v105-1} with $m_S=50\,\mathrm{GeV}$ and $\lambda_{HS}=0.01$:

\begin{assistantcall}{ComputeUFORate}{heptapod@3.14.23}
\begin{phtoolinput}
\begin{lstlisting}[style=assistantjson,frame=none,xleftmargin=0pt,xrightmargin=0pt,aboveskip=2pt,belowskip=0pt]
model="model/UFO",
process="h > sz2 sz2",
param_card="checks/width_point.dat"
\end{lstlisting}
\end{phtoolinput}
\begin{phtoolresult}
\begin{lstlisting}[style=assistantjson,frame=none,xleftmargin=0pt,xrightmargin=0pt,aboveskip=2pt,belowskip=0pt]
width_GeV: 0.0011578439725264363
msq_summed: "4*lamHS^2*vev^2"
\end{lstlisting}
\end{phtoolresult}
\end{assistantcall}

A separate call specifies the interaction directly, without consuming the UFO:

\begin{assistantcall}{ComputeDecayRate}{heptapod@3.14.23}
\begin{phtoolinput}
\begin{lstlisting}[style=assistantjson,frame=none,xleftmargin=0pt,xrightmargin=0pt,aboveskip=2pt,belowskip=0pt]
diagram={
  "topology": "decay_1to2",
  "initial": [{"label": "h", "spin": 0, "mass": "mh"}],
  "final": [{"label": "S", "spin": 0, "mass": "ms"},
            {"label": "S", "spin": 0, "mass": "ms"}],
  "vertices": [{"type": "sss", "coupling": "g"}]
},
assume_real_couplings=true
\end{lstlisting}
\end{phtoolinput}
\begin{phtoolresult}
\begin{lstlisting}[style=assistantjson,frame=none,xleftmargin=0pt,xrightmargin=0pt,aboveskip=2pt,belowskip=0pt]
(*@$\displaystyle \Gamma=\frac{g^2\sqrt{m_h^4-4m_h^2m_S^2}}{32\pi m_h^3},\qquad \text{identical-particle factor}=2$@*)
\end{lstlisting}
\end{phtoolresult}
\end{assistantcall}

Substituting $g=2\lambda_{HS}v$ reproduces the UFO-derived width at numerical precision.

All six implementations retain coupling checks, but their verification coverage differs. Five also evaluate a numerical decay rate, whereas \textsf{Model-C3} stops at model and import checks.

\clearpage
\bibliography{phenomaton,bibliography/agentic-hep,bibliography/trial-traces,tool-citations/references}{}
\bibliographystyle{JHEP}
\end{document}